\documentclass[final,12pt,authoryear]{elsarticle}

\usepackage{amsthm}
\usepackage{subcaption}

\newtheorem{theorem}{Theorem}[section]
\newtheorem{lemma}{Lemma}[section]
\newtheorem{proposition}{Proposition}[section]

\newtheorem{definition}{Definition}[section]

\newtheorem{remark}{Remark}[section]

\usepackage{amsmath, amssymb, graphicx, mathtools}
\usepackage{natbib}
\usepackage[a4paper, total={6.5in, 9.5in}]{geometry}
\usepackage{booktabs}
\usepackage{hyperref}
\usepackage{bbm}
\usepackage[ruled,linesnumbered,vlined]{algorithm2e}
\usepackage{xcolor}  
\usepackage{graphicx}
\usepackage{placeins}
\usepackage{amssymb}

\usepackage{array}
\newcolumntype{?}{!{\vrule width 1.1pt}}

\journal{transportation research}

\begin{document}
\begin{frontmatter}
\title{On the Collision Risk of Stochastic Traffic: Analytical Approximation in 2D and 3D Spaces for Generic Vehicles} 

\author[a]{Hao Zhang}\
\author[a]{Zihao Li}\
\author[a]{Keshu Wu}\
\author[a]{Domnique Lord}\
\author[b]{Zhengzhong Tu}
\author[a]{Yang Zhou\corref{cor1}}
\affiliation[a]{organization={Zachry Department of Civil and Environmental Engineering, Texas A\&M University},
            addressline={Engineering Building, 201 Dwight Look}, 
            city={College Station},
            postcode={77840}, 
            state={TX},
            country={USA.}}
\affiliation[b]{organization={Department of Computer Science and Engineering, Texas A\&M University},
            addressline={PETR 220}, 
            city={College Station},
            postcode={77843}, 
            state={TX},
            country={USA.}}            

\cortext[cor1]{Corresponding author: yangzhou295@tamu.edu}

\begin{abstract}
This paper presents a unified analytical framework for estimating collision risk in stochastic traffic environments, applicable to both two-dimensional ground vehicles and three-dimensional aerial generic vehicles. By modeling each vehicle’s dynamics as a stochastic differential equation incorporating generic drift and diffusion terms to capture control inputs and exogenous uncertainties, this paper formulates collision as a first-exit (first-passage) problem from a safe set. We further derive the Kolmogorov backward equation (KBE) for the transition density and the associated survival-probability, transiting the stochastic collision problem into a standard partial differential equation (PDE). The general theory is illustrated on two canonical examples—a planar bicycle model for ground vehicles and a fixed-wing point-mass model for flying cars—where explicit forms of the infinitesimal generator and boundary conditions are specified. The numerical solution of the Kolmogorov backward PDE can be obtained via a finite-difference method. This framework is validated via Monte Carlo simulations, which demonstrate close agreement between analytical approximations and empirical estimates, while achieving substantial computational savings. The KBE approach reduces the computational budget by approximately \(99\,\%\) (ground) and \(98\,\%\) (flying) relative to Monte-Carlo simulation.

\end{abstract}



\end{frontmatter}



\section{Introduction}
Vehicles, whether drones, ground vehicles, or vessels operating in any domain, are at the forefront of a rapidly evolving transportation landscape \citep{wang2023applications,hashali2024route}. Recently, autonomous trucking fleets and AI-directed cargo vessels have undergone extensive pilot programs \citep{zhang2023design}, while prototype flying cars have completed initial urban test flights to assess their viability in congested airspace \citep{marzouk2022urban}. These advancements underscore a rapidly shifting paradigm in personal and commercial mobility, with increased demand for robust real-time safety protocols across diverse operational environments. Traditional safety analysis methods, which rely heavily on passive statistical approaches to interpret crash data and identify risk factors, often fall short in capturing the full complexity of vehicle crashes and the associated risks \citep{everdij2016safety,chandler2013signalized}. This shortfall is partly due to the infrequent nature of such rare but high-impact collision events \citep{zheng2014traffic,li2025simulating}. Although statistical and machine learning approaches provide insights into contributing factors behind potential crashes or risks, they do not offer the detailed analysis needed for each individual vehicle \citep{ahmed2023study}. These entities can be highly heterogeneous, with their performance and safety outcomes directly influenced by control inputs \citep{wang2023empirical}.

To proactively prevent potential crashes, surrogate safety measures (SSMs) are usually designed to identify factors and quantify potential conflict risks before collisions occur \citep{wang2021review}. Numerous SSMs have been developed for roadway transportation networks, employing evaluation metrics such as the traditional Time-to-Collision (TTC), Post-Encroachment Time (PET), and Deceleration Rate to Avoid a Crash (DRAC). These measures often rely on simplified vehicle dynamics and focus primarily on ground vehicles \citep{nikolaou2023review}. In general, identifying an SSM involves solving a set of ordinary differential equations (ODEs), each describing the ground motion of a vehicle. By determining the earliest time at which a vehicle’s distance reaches the collision boundary, one can compute the time to collision \citep{li2024beyond}. One widely adopted measure is TTC, introduced in 1972 by \cite{hayward1972near}, which assumes that vehicles maintain a constant speed. Building on this foundation, many prevailing SSMs either relax the constant speed assumption to account for acceleration \citep{cooper1976traffic} or incorporate momentum conservation \citep{laureshyn2017search}. Typically, these SSMs are derived on a case-by-case basis. However, until very recently, \cite{li2024beyond} proposed a general framework for SSMs grounded in the principles of ODEs, adaptable to various highway geometries and capable of incorporating vehicle dynamics with varying levels of fidelity for ground vehicles.

The studies mentioned above are mainly based on deterministic safety analysis, ignoring the stochasticity inherent in traffic. Recent SSMs integrate parametric uncertainties—\textit{e.g.}, reaction times and braking capacities—to enhance risk estimates \citep{kuang2015does,zhao2017analysis,basak2013modeling,zhang2025anticipatory,wang2014evaluation,pawar2020modelling,hsieh2022simulation}. However, they still overlook non-parametric uncertainties such as random attention shifts and environmental disturbances \citep{corbetta2021uncertainty,luo2023driver,wu2025ai2,wu2024hypergraph}. To address such inherent uncertainties, researchers have increasingly adopted stochastic modeling frameworks based on Brownian motion, often represented using Wiener processes~\citep{feller1991introduction}. Brownian motion, which describes the random, continuous movement observed in particles suspended in a fluid, provides a mathematical foundation for representing uncertainty in dynamic systems due to its normally distributed and independent increments, as explained by the Central Limit Theorem \citep{einstein1905movement,doob1968edward}.  Leveraging these characteristics, traffic researchers have developed car-following models using stochastic differential equations (SDEs) to more accurately capture driving variability and replicate observed traffic oscillations \citep{mao2024internal, sumalee2011stochastic, kendziorra2016stochastic}. For instance, \cite{wang2020stability} employed frequency-domain analysis to examine the stability of stochastic linear car-following models, while \cite{chen2012behavioral} used the Ornstein–Uhlenbeck process to simulate car-following behavior and reproduce shockwave propagation. Similarly, \cite{laval2014parsimonious} showed that introducing the Weiner process into drivers’ desired acceleration can effectively replicate the spontaneous formation and propagation of traffic oscillations observed in real-world conditions. Despite these contributions, most existing studies have mainly focused on traffic flow modeling while leaving the safety implications of stochastic traffic dynamics largely underexplored.

To this end, prevailing SSMs remain largely scenario-specific with oversimplified, deterministic ODE dynamics that ignore inherent stochasticity, especially nonparametric variations and their safety implications~\citep{li2024beyond}. At the same time, SDE-based traffic flow models grounded in Brownian motion provide richer vehicle dynamics but lack integration with active safety analysis~\citep{laval2014parsimonious}. We bridge these gaps by introducing a unified stochastic safety framework that represents general vehicle motion, ground and aerial, as SDEs driven by Wiener noise in both 2D and 3D domains. By recasting stochastic TTC as a first-passage problem via the Kolmogorov backward equation (KBE)~\citep{dynkin1989kolmogorov}, we obtain a parabolic PDE formulation of collision-time distributions solvable with existing numerical methods. This approach deepens our understanding of collision dynamics and lays the foundation for real-time, high-fidelity safety interventions in stochastic autonomous traffic.

This rest of the paper is structured as follows.
Section \ref{sec:first-exit} sets out a unified stochastic active‑safety analysis framework that covers both two‑dimensional ground traffic and three‑dimensional aerial traffic.
Based on that, the collision‑risk assessment is further formulated as a first‑passage problem and derives the associated KBE, whose solution yields the distribution of the stochastic collision time (or first-passage time).
Section \ref{sec:numerical_scheme} develops a finite‑difference scheme for numerically solving the KBE.
Section \ref{sec:experiments_design} applies the framework to two representative collision scenarios, a ground vehicle at an intersection and a fixed‑wing drones merge manoeuvre.
Finally, Section~\ref{sec:conclusions} summarizes the main contributions and concludes the study.   

\section{A general stochastic active safety analysis framework for 2D and 3D traffic}
This section firstly presents a deterministic vehicle–dynamics model that
specialises, for illustration, to a planar bicycle model (ground vehicle) and
a six-state point-mass model (flying vehicle).  
Based on that, the deterministic models are further extended to the stochastic setting by embedding
Wiener noise, yielding a compact
SDE representation that captures
unmodelled disturbances.  Given the stochastic formulation, the stochastic high-fidelity time-to-collision (SHF-TTC) is formulated as
a first-passage (exit-time) problem, whose
distribution can be computed by solving the associated PDE. 
\label{sec:first-exit}

\subsection{Deterministic vehicle dynamics}
Before moving on to stochastic traffic, we first consider a general motion model for a ground vehicle or a flying vehicle indexed by \( i \in V \), where \( V \) denotes the set of all vehicles in the environment. Because this study revolves around collision risk, it is natural to
describe motion in the relative frame of two vehicles \(i\) and \(j\).
The state and control input in the relative frame are defined as: $Z(t)=Z_i(t)-Z_j(t)$ , $u(t)=\bigl[u_i(t)^{\!\top},\,u_j(t)^{\!\top}\bigr]^{\!\top}$. For each vehicle, the state vector \(Z_i(t)\in\mathbb{R}^n\) collects its
position, orientation, and velocity–related variables, while the control
input \(u_i(t)\in\mathbb{R}^m\) contains the commanded accelerations,
steering angles, and similar actuations. 
The dynamics of the relative state between the two vehicles are described by the following deterministic ODE:
\begin{equation}
  \frac{dZ(t)}{dt}= \;f\!\bigl(Z(t),u(t)\bigr)
  \label{eq:rel_ode}
\end{equation}
where \( f: \mathbb{R}^n \times \mathbb{R}^{2m} \rightarrow \mathbb{R}^n \) defines the nonlinear dynamics of vehicles' relative state, mapping the current state and control input to the time derivative of the state. This function captures both kinematic and dynamic behavior and can accommodate various vehicle models such as bicycle \citep{li2024beyond}, Dubins \citep{li2025closed,li2025time}, or more complex aerial dynamics \citep{gupte2012survey}. To make this abstraction concrete, this study demonstrates how Eq.~\eqref{eq:rel_ode} specializes to two representative cases: (i) a planar bicycle model for a ground car and (ii) a six-state point-mass model for a fixed-wing aircraft.

\paragraph{Ground-vehicle example (bicycle model)}
The planar bicycle model \citep{rajamani2011vehicle} is represented as:
\begin{equation}
\begin{alignedat}{2}
\frac{dx_i}{dt} &= v_i\cos\theta_i, 
&\quad \frac{dy_i}{dt} &= v_i\sin\theta_i,\\
\frac{dv_i}{dt} &= a_i,             
&\quad \frac{d\theta_i}{dt} &= \frac{v_i}{L}\tan\!\bigl(\delta_i\bigr)
\end{alignedat}
\label{eq:bicycle_model}
\end{equation}
where \(x_i,y_i\) are the planar coordinates, \(v_i\) the speed,
\(\theta_i\) the heading, \(a_i\) the longitudinal acceleration,
\(\delta_i\) the steering angle, and \(L\) the wheelbase.
Define the relative state between vehicles \(i\) and \(j\) as \(Z(t) = [\,x_i(t) - x_j(t),\; y_i(t) - y_j(t),\; v_i(t) - v_j(t),\; \theta_i(t)- \theta_j(t)\,]^\top \in \mathbb{R}^4.\)
Control input is defined as \(u(t) = [\,a_i,\; \delta_i,\; a_j,\; \delta_j\;]^\top \in \mathbb{R}^4.\)
Under the bicycle model, the deterministic drift \(f(Z,u)\) in Eq.~\eqref{eq:rel_ode} is represented as:
\begin{equation}
\label{eq:bicycle_driftterm}
f(Z,u)=
\begin{bmatrix}
v_i\cos\theta_i - v_j\cos\theta_j\\
v_i\sin\theta_i - v_j\sin\theta_j\\
a_i - a_j\\
\frac{v_i}{L}\tan\!\bigl(\delta_i\bigr) - \frac{v_j}{L}\tan\!\bigl(\delta_j\bigr)
\end{bmatrix}
\end{equation}

\paragraph{Flying-vehicle example (fixed-wing point-mass model)}
The six-state point-mass aircraft model \citep{stevens2015aircraft} obeys
\begin{equation}
\begin{alignedat}{3}
\frac{d x_i}{d t} &= v_i\cos\gamma_i\cos\chi_i, 
&\quad \frac{d y_i}{d t} &= v_i\cos\gamma_i\sin\chi_i, 
&\quad \frac{d z_i}{d t} &= v_i\sin\gamma_i,\\[0.75ex]
\frac{d v_i}{d t} &= \frac{I_i - D(v_i)}{m_i} - g\sin\gamma_i, 
&\quad \frac{d \gamma_i}{d t} &= \frac{L(v_i)\cos\phi_i}{m_i\,v_i} - \frac{g\cos\gamma_i}{v_i}, 
&\quad \frac{d \chi_i}{d t} &= \frac{L(v_i)\sin\phi_i}{m_i\,v_i\cos\gamma_i}
\end{alignedat}
\label{eq:fixed_wing_point_mass_i}
\end{equation}
where \(x_i,y_i,z_i\) are the position, \(m_i\) the mass, \(g\) the gravitational acceleration, \(v_i\) the true airspeed, \(\gamma_i\) the flight-path angle , \(\chi_i\) the heading angle, \(I_i\) the control inputs thrust and \(\phi_i\) the bank angle. \(D(v_i)\) and \(L(v_i)\) are the aerodynamic drag and lift forces, respectively, given by:
\begin{equation}
D(v_i)=\tfrac12\,\rho\,C_D\,S\,v_i^2,
\quad
L(v_i)=\tfrac12\,\rho\,C_L\,S\,v_i^2
\label{eq:aero_forces}
\end{equation}
where  
$\rho$ is the air-density (kg\,m\(^{-3}\)),  
$C_D$ and $C_L$ are the dimensionless drag and lift coefficients, respectively, and  
$S$ is the reference wing (planform) area (m\(^2\)).
Define the relative state between aircraft \(i\) and \(j\) as 
\(\displaystyle Z(t)=[\,x_i(t)-x_j(t),\;y_i(t)-y_j(t),\;z_i(t)-z_j(t),\;v_i(t)-v_j(t),\;\gamma_i(t)-\gamma_j(t),\;\chi_i(t)-\chi_j(t)\,]^\top\in\mathbb{R}^6\), 
and the control input as 
\(\displaystyle u(t)=[\,I_i(t),\;\phi_i(t),\; I_j(t),\; \phi_j(t)\,]^\top\in\mathbb{R}^4\).    
Under the point‐mass model Eq.~\eqref{eq:fixed_wing_point_mass_i}, the deterministic drift \(f(Z,u)\) in Eq.~\eqref{eq:rel_ode} is:
\begin{equation}
\label{eq:flying_driftterm}
f(Z,u)=
\begin{bmatrix}
v_i\cos\gamma_i\cos\chi_i - v_j\cos\gamma_j\cos\chi_j\\[0.5ex]
v_i\cos\gamma_i\sin\chi_i - v_j\cos\gamma_j\sin\chi_j\\[0.5ex]
v_i\sin\gamma_i - v_j\sin\gamma_j\\[0.5ex]
\dfrac{I_i - D(v_i)}{m_i} - g\sin\gamma_i \;-\;\bigl[\tfrac{I_j - D(v_j)}{m_j}-g\sin\gamma_j\bigr]\\[1.5ex]
\dfrac{L(v_i)\cos\phi_i}{m_iv_i} - \dfrac{g\cos\gamma_i}{v_i}
\;-\;\Bigl[\tfrac{L(v_j)\cos\phi_j}{m_jv_j}-\tfrac{g\cos\gamma_j}{v_j}\Bigr]\\[1.5ex]
\dfrac{L(v_i)\sin\phi_i}{m_iv_i\cos\gamma_i}
\;-\;\dfrac{L(v_j)\sin\phi_j}{m_jv_j\cos\gamma_j}
\end{bmatrix}
\end{equation}

\subsection{Stochastic extension of the vehicle dynamics}
The deterministic formulations above describe nominal motion (see Eq.~\eqref{eq:rel_ode}), but real vehicles seldom evolve exactly according to those equations. In practice, unmodelled uncertainties—such as wind gusts, variations in road-surface friction, and sensor or actuator noise—perturb the vehicle dynamics \citep{rajamani2011vehicle}. To account for these unmodelled uncertainties,this study employs Wiener (Brownian) noise as an exogenous disturbance to model stochastic effects \citep{oksendal2013stochastic}. By incorporating the Wiener noise, the stochastic vehicle dynamics are written as the SDE form:
\begin{equation}
    dZ(t) = \underbrace{f(Z(t), u(t))dt}_{\text{drift term}} + \underbrace{\Gamma(Z(t), u(t))dW(t)}_{\text{diffusion term}}
    \label{eq:rel_sde}
\end{equation}
which is a general form to represent a stochastic process \citep{ito1951stochastic}. The first term represents the deterministic part (often called drift term), capturing how the relative state evolves under the control input $u(t)$. The second term is the diffusion term, which models exogenous disturbances of the vehicle relative state. \(\Gamma(Z(t),u(t))\in\mathbb{R}^{n\times l}\) is the \emph{diffusion matrix} that scales the Wiener noise.  
For example, when the number of independent noise sources equals the state dimension (\(l=n\)), a common choice is the diagonal form
\(
  \Gamma \;=\; \operatorname{diag}(\sigma_1,\sigma_2,\ldots,\sigma_n),
\)
where each \(\sigma_i>0\) represents the noise intensity (standard deviation) associated with the \(i\)-th state component.
 $\Gamma(Z(t), u(t))$ could be dependent on state and control input, representing the noise level can vary in time or with the vehicle’s state (e.g., stronger noise at higher speeds). $dW(t) \in \mathbb{R}^l$ is represented as: $dW(t)=\bigl(dw_1(t),\,dw_2(t),\,\dots,\,dw_l(t)\bigr),$ where each $dw_i(t), i\in\{1,2,\dots,l\}$ is one-dimensional Wiener process, given by \citep{wiener1923differential}:
\begin{equation}
    dw_i(t) \sim \mathcal{N}(0, dt)
\end{equation}
which implies that over a small-time interval $dt$, the stochastic increment $dw_i(t)$ is normally distributed with mean 0 and variance $dt$. Based on the work by \cite{li2024beyond}, given the deterministic ODEs of the vehicles, as shown in Eq.~\eqref{eq:rel_ode}, the high-fidelity time of collision (HF-TOC) of the ground vehicles can be computed as following:
\begin{equation}
  t^{*}
  \;=\;
  \inf\bigl\{\,t\ge t_0 \;\bigm|\; g\, \!\bigl(Z(t)\bigr)=r\,\bigr\}
  \label{eq:ttc}
\end{equation}
where $t_0 > 0$ denotes the time at which the HF-TOC is calculated, \(g(\cdot)\) denotes a general function to model the dynamics of the two vehicles’ distance at time $t$, $r$ denotes the collision threshold. For example, if the two ground vehicles travel on a flat plane, a
natural choice is the Euclidean distance
\(
  g\,\!\bigl(Z(t)\bigr)=\sqrt{\Delta x(t)^{2}+\Delta y(t)^{2}}
\), where $\Delta x = x_i- x_j$ and $\Delta y = y_i- y_j$. The high-fidelity TTC is then obtained by subtracting the evaluation instant \(t_0\) from the HF-TOC.

\begin{figure}[ht]
    \centering
    \begin{subfigure}[b]{0.49\textwidth}
        \centering
        \includegraphics[width=\linewidth]{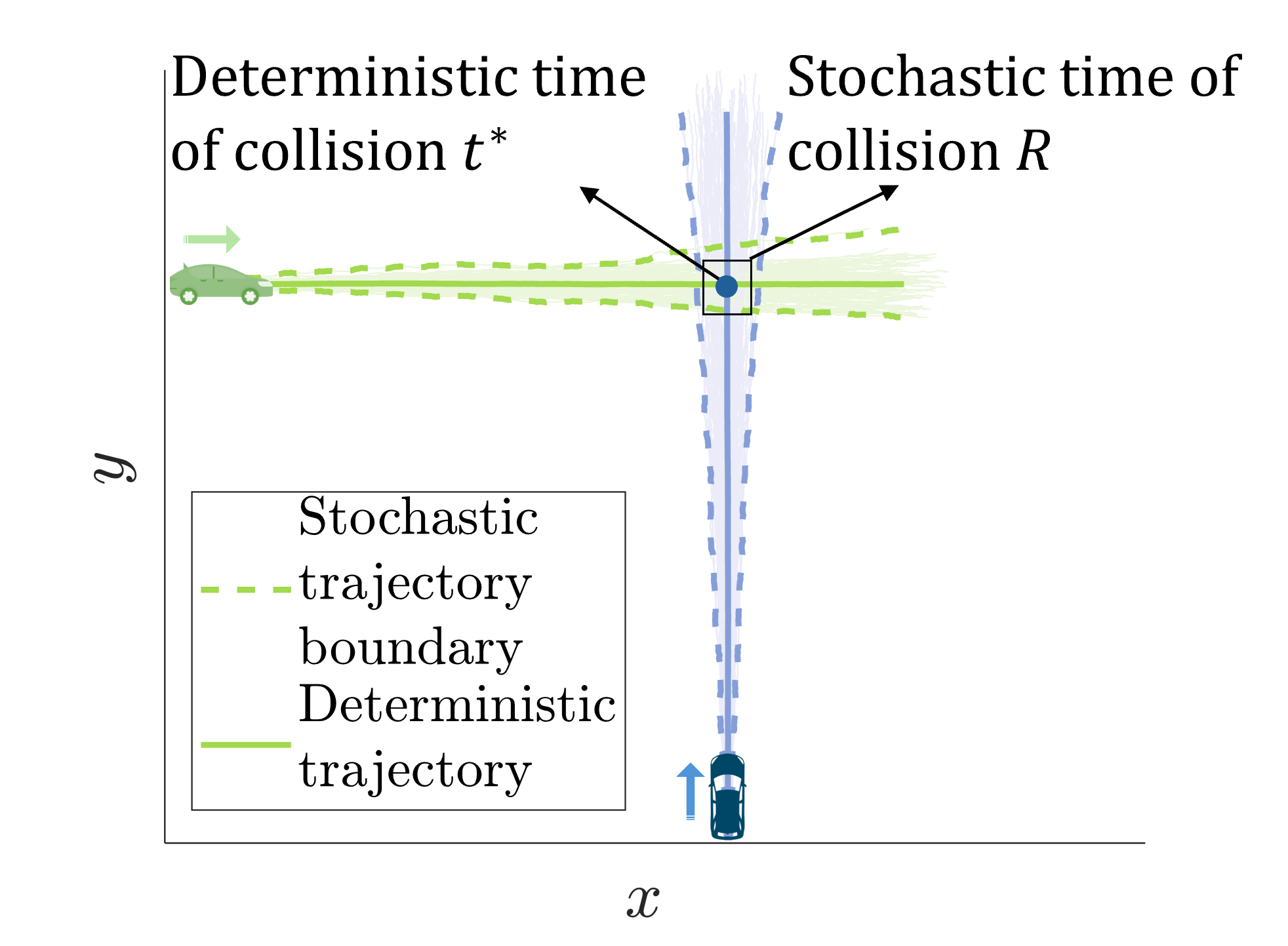}
        \caption{Ground vehicle}
        \label{fig:fig1_a}
    \end{subfigure}%
    \hfill
    \begin{subfigure}[b]{0.49\textwidth}
        \centering
        \includegraphics[width=\linewidth]{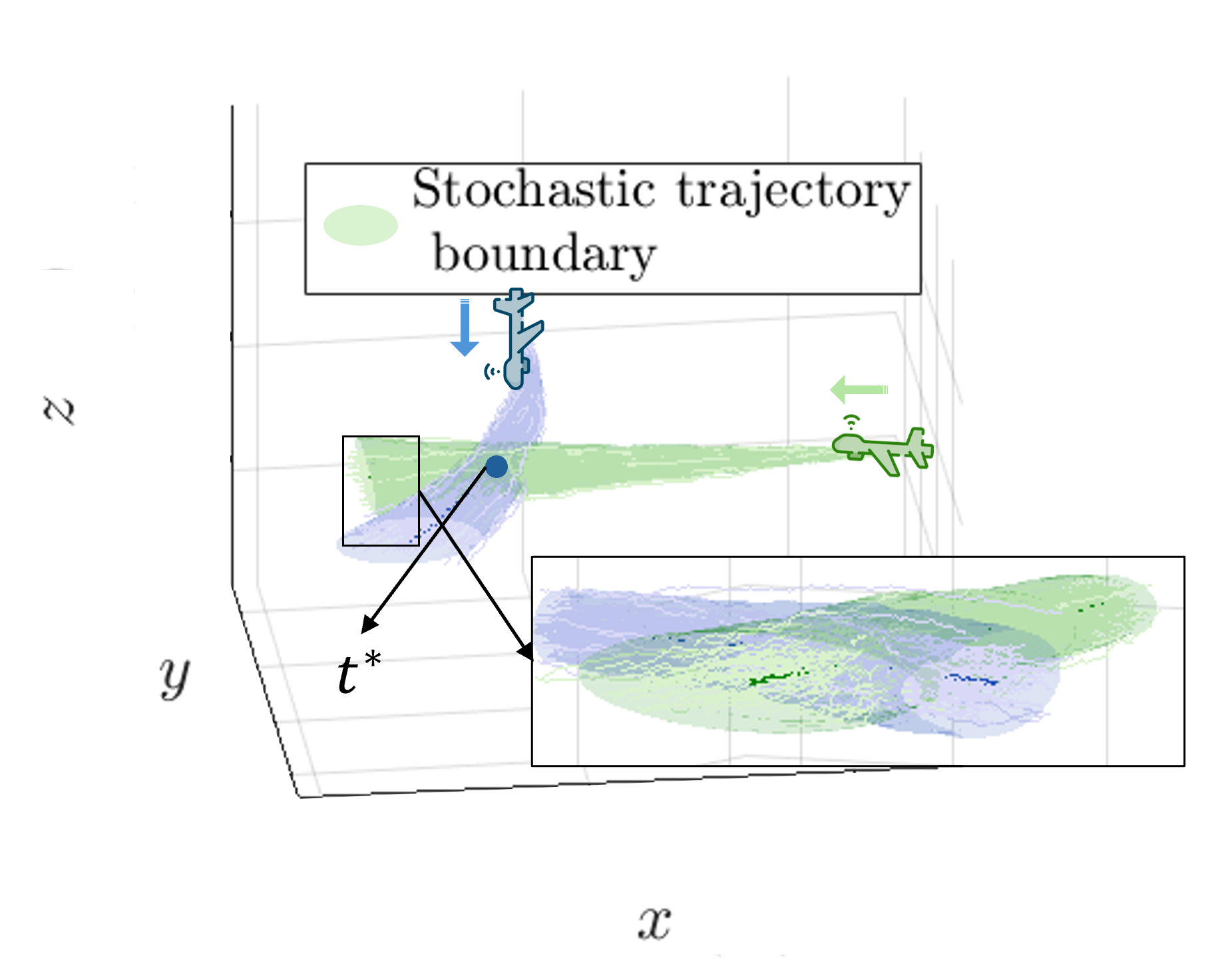}
        \caption{Flying vehicle}
        \label{fig:fig1_b}
    \end{subfigure}
    \caption{Illustration of stochastic vehicle collision time.}
    \label{fig:fig_1}
\end{figure}

As shown in Eq.~\eqref{eq:ttc}, in deterministic scenarios, if $g(\cdot) = r$, $t \geq t_0$ exists solutions, $t^*$ is the minimum value of the solutions $t$. If the solution does not exist, the vehicles do not have a collision risk. When the exogenous disturbances are introduced, the solution of the $g(\cdot) = r, t \geq t_0$ are random variables. Since the vehicle states follow the SDE, a single initial condition $Z(0)$ yields a distribution (family) of sample paths $Z(t)$ and each realization of the noise (Wiener process) gives a different solution \citep{oksendal2013stochastic}.
Thus, when the vehicle states are influenced by random noise, the HF-TOC ($t^*$) becomes a random variable, denoted as $T$. Fig.~\ref{fig:fig_1} intuitively illustrates this concept for both ground and aerial vehicle scenarios. Under deterministic dynamics, the HF-TOC is a fixed time $t^*$. However, when stochastic disturbances are introduced, the deterministic trajectory gives rise to multiple stochastic trajectories, each associated with a potentially different collision time. This leads to a distribution of collision times, rather than a single deterministic value. Thus, in this study, $T$ represents the stochastic high-fidelity time of collision (SHF-TOC).

In the context of the random variable \(T\) defined by the stochastic vehicle dynamics, we seek to characterize both its expected value \(\mathbb{E}[T]\) and its cumulative distribution function (CDF) \(F(t)\). \(\mathbb{E}[T]\) quantifies the average remaining time before a potential collision, whereas \(F(t)\) reveals the variability around that average and the likelihood of early or late collision events—information that is crucial for robust risk assessment and control design. By the definition of HF-TOC, as shown in Eq.~(\ref{eq:ttc}), \(g(\cdot)\) denotes the inter-vehicle distance and \(r\) the critical collision distance.  This expression identifies HF-TOC as the instant when the safety margin first breaches the collision threshold, making it exactly the “exit time” from the safe set \((r,\infty)\).  Consequently, the problem of finding the statistical properties of SHF-TOC is naturally cast as a first-passage (or exit-time) problem for a stochastic process—a framework that has been extensively developed in fields such as chemical physics and finance \citep{redner2001guide}.

\subsection{First-passage problem formulation}
\label{sec:first_passage_formulation}
To cast the SHF-TOC evaluation as a first–passage problem, introduce  
the safe region \(\Omega=\{Z\in\mathbb{R}^{n}\colon g(Z(t))>r\}\), and its boundary region \(\Phi=\{Z\in\mathbb{R}^{n}\colon g(Z(t))=r\}\).
Then the SHF-TOC ($T$) can be represented as the first time exiting the safe region $\Omega$ or reaching the boundary region $\Phi$. Formally, it is the first-passage time:
\begin{equation}
    T=\inf\{t\geq t_{0}|Z(t)\in\Phi\}
    \label{eq:s_ttc}
\end{equation}
where $T$ represents the earliest time to reach the collision boundary $\Phi$. Throughout the remainder of the paper we refer to \(T\) as
the first-passage time, which is equivalent to the SHF-TTC in this context.  Eq.~\eqref{eq:s_ttc} is the stochastic counterpart of Eq.~\eqref{eq:ttc}.  As previously declared, $T$ is a random variable; this study is interested in the expectation $\mathbb{E}(T)$ and CDF $T{\sim}F(z_{t_{0}},t)$, where $z_{t_{0}}$ represents the state at time $t_{0}$. The CDF of $T$ is defined as:
\begin{equation}
    T{\sim}F(z_{t_{0}},t)=\mathbb{P}(T\leq t|Z(t_{0})=z_{t_{0}})
\end{equation}
where $\mathbb{P}$ represents the state probability (or marginal probability). To characterize $T{\sim}F(z_{t_{0}},t)$, we can start by defining a survival probability $G(z_{t_{0}},t)$ as follows:
\begin{equation}
    G(z_{t_{0}},t)=\mathbb{P}(T>t|Z(t_{0})=z_{t_{0}})=\mathbb{P}(Z(t)\in\Omega|Z(t_{0})=z_{t_{0}})
\end{equation}
which implies the probability that the stochastic process $Z(t)$ remains in the safe region $\Omega$ by time $t$. Then $F(z_{t_{0}},t)$ can be obtained as: 
\begin{equation}
F(z_{t_{0}},t)=1-\mathbb{P}(T>t|Z(t_{0})=z_{t_{0}})=1-G(z_{t_{0}},t)
\label{eq:cdf}
\end{equation}
To characterize \(G(z_{t_{0}},t)\), we first recall the Markov property of the solution of the SDE in Eq.~\eqref{eq:rel_sde}. The solution of the SDE is a stochastic process denoted as \(\{Z(t)\}_{t\ge0}\).
\begin{definition}[Markov Property {\citep{blumenthal1957extended}}]
\label{def:markov_property}
A stochastic process \(\{Z(t)\}_{t\ge0}\) satisfies the Markov property if, for any \(0\le s\le t\) and any measurable set \(A\),
\begin{equation}
\mathbb{P}\bigl(Z(t)\in A \mid \sigma(Z(r)\!:\!0\le r\le s)\bigr)
=
\mathbb{P}\bigl(Z(t)\in A \mid Z(s),s\bigr)
\label{eq:markov_property}
\end{equation}
where \(\sigma(Z(r)\!:\!0\le r\le s)\) is the history of the process up to time \(s\). The Markov property implies that once you know the current state of the process, its future behavior depends only on the current state and not on how it arrived there (the past history).
\end{definition}

\begin{proposition}
\label{pro:markov_process}
Let \(Z(t)\) be the unique solution of the SDE in Eq.~\eqref{eq:rel_sde}.  Then \(Z(t)\) is a Markov process.
\end{proposition}

\begin{proof}
The solution \( Z(t) \) to the SDE~\eqref{eq:rel_sde} is interpreted in the Itô sense and is given by the integral form~\citep{oksendal2013stochastic,ito1951stochastic},
\begin{equation}
Z(t) = Z(0) + \int_{0}^{t}f\bigl(Z(\tau),u(\tau)\bigr)\,d\tau
           + \int_{0}^{t}\Gamma\bigl(Z(\tau),u(\tau)\bigr)\,dW(\tau)
\label{eq:sde_integral_full}
\end{equation}
and splitting at \(s\le t\) gives
\begin{equation}
Z(t)=Z(s)+\int_{s}^{t}f\bigl(Z(\tau),u(\tau)\bigr)\,d\tau
       +\int_{s}^{t}\Gamma\bigl(Z(\tau),u(\tau)\bigr)\,dW(\tau)
\label{eq:sde_integral_split}
\end{equation}
Since the future increments \(W(\tau)-W(s)\) are independent of \(\sigma(Z(r):r\le s)\), conditioning on the full history up to \(s\) is equivalent to conditioning on \(Z(s)\) alone.  Hence \(Z(t)\) satisfies Definition~\ref{def:markov_property}.
\end{proof}

By Proposition~\ref{pro:markov_process}, \(Z(t)\) is a Markov process, so the survival probability $G(z_{t_{0}},t_{1})$ can be written in terms of its transition probability $p$:
\begin{equation}
    G(z_{t_{0}},t_{1})= \mathbb{P}(Z(t_1)\in\Omega|Z(t_{0})=z_{t_{0}}) =\int_{\Omega}p(z_{t_{1}},t_{1}|z_{t_{0}},t_{0})dz_{t_{1}}
    \label{eq:survivalpr}
\end{equation}
where $p(z_{t_{1}},t_{1}|z_{t_{0}},t_{0})$ represents the transition probability which is defined as:
\begin{equation}
   p(z_{t_{1}},t_{1}|z_{t_{0}},t_{0}):=\mathbb{P}(Z(t_{1})=z_{t_{1}}|Z(t_{0})=z_{t_{0}})
\end{equation}
which represents the probability that the process is in state $z_{t_{1}}$ at time $t_{1}$, given it started in state $z_{t_{0}}$ at time $t_{0}$. Given that a collision represents an absorbing state, this study imposes the absorbing boundary condition:
\begin{equation}
    p(z_{t_{1}},t_{1}|z_{t_{0}},t_{0})=0, z_{t_{0}}\in\Phi
    \label{eq:transition_absorbing}
\end{equation}
which implies once a collision occurs, the stochastic process $Z(t)$ remains in that state permanently.
To compute \(p\) (and, by extension, \(G\) and \(F\)) without resorting to expensive Monte-Carlo sampling, this study exploits a key fact: under smoothness assumptions, the transition density satisfies the Kolmogorov backward equation (KBE)~\citep{dynkin1989kolmogorov}. 
The KBE describes how the future–state probability seen at \((z_{t_{1}},t_{1})\) propagates backward in time to the earlier state \((z_{t_{0}},t_{0})\).  Intuitively, the equation answers the question:
“Starting from the future target state \((z_{t_{1}},t_{1})\), at what instantaneous rate does probability arrive at (or depart from) the earlier state \((z_{t_{0}},t_{0})\) as we step an infinitesimal \(\Delta t\) backward in time?”
That instantaneous rate is supplied by the infinitesimal generator \(\mathcal{L}\)~(\citep{oksendal2013stochastic}) of the stochastic process, which packages the drift and diffusion coefficients of the underlying SDE (see Eq.\eqref{eq:rel_sde}). The infinitesimal generator $\mathcal{L}$, which characterizes the stochastic process’s instantaneous (infinitesimal) evolution, is formally defined by\citep{oksendal2013stochastic}:
\begin{equation}
\begin{aligned}
\mathcal{L}\,p(z_{t_{1}},t_{1}\mid z_{t_{0}},t_{0})
&= \lim_{\Delta t \to 0} \frac{\mathbb{E}\bigl[p(z_{t_{1}+\Delta t},t_{1}+\Delta t\mid z_{t_{0}},t_{0}) - p(z_{t_{1}},t_{1}\mid z_{t_{0}},t_{0})\bigr]}{\Delta t} \\
&= \frac{\mathbb{E}\bigl[d\,p(z_{t_{1}},t_{1}\mid z_{t_{0}},t_{0})\bigr]}{dt}\,
\end{aligned}
\label{eq:infinitesimal}
\end{equation}
$\mathcal{L}$ captures the expected rate of change of the transition probability in the state space (because the state moves stochastically) over an infinitesimal time interval \citep{oksendal2013stochastic}. The expected value is utilized because the transition probability is a random variable due to the stochastic Weiner process.The KBE then states that the backward‐time derivative of the transition probability equals the negative action of \(\mathcal{L}\) on that transition probability. 
\begin{theorem}[Kolmogorov Backward Equation {\citep{dynkin1989kolmogorov}}]
\label{the:kbe}
Let \(p(z_{t_{1}},t_{1}\mid z_{t_{0}},t_{0})\) be the transition probability of the Markov process \(Z(t)\).  Then for \(0\le t_{0}<t_{1}\),
\begin{equation}
\partial_{t_{0}}p(z_{t_{1}},t_{1}|z_{t_{0}},t_{0})+\mathcal{L}p(z_{t_{1}},t_{1}|z_{t_{0}},t_{0})=0
\label{eq:kbe}
\end{equation}
where $\partial_{t_{0}}p(z_{t_{1}},t_{1}|z_{t_{0}},t_{0})$ denotes the partial differential with respect to start time $t_{0}$, which represents the backward in time.
\end{theorem}
To compute the infinitesimal generator \(\mathcal{L}\) in the KBE, we require two key ingredients: first, that the transition density \(p(z_{t_{1}},t_{1}\mid z_{t_{0}},t_{0})\) is sufficiently smooth; and second, a stochastic chain rule to express its differential.  We address these in turn.

\begin{theorem}[Smoothness of Transition Probability {\citep{friedman2008partial,stroock1972support}}]
\label{the:smoothness}
Consider the SDE defined by Eq.~\eqref{eq:rel_sde}.  If  
\begin{enumerate}[(i)]
  \item $\Gamma(Z,u)\Gamma(Z,u)^{T}\succeq\lambda I$ for some $\lambda>0$,  and  
  \item both the drift \(f(Z,u)\) and \(\Gamma(Z,u)\) are smooth in \((Z,t)\),  
\end{enumerate}
then the solution \(Z(t)\) admits a transition density \(p(z_{t_{1}},t_{1}\mid z_{t_{0}},t_{0})\) that is smooth in its arguments.
\end{theorem}

\begin{remark}
\label{remark:smoothness_examples}
The relative–state SDEs of both illustrative systems  
the ground‐vehicle bicycle model (see Eq.~\eqref{eq:bicycle_driftterm}), and the fixed‐wing point‐mass model (see Eq.~\eqref{eq:flying_driftterm}),
augmented with the diagonal diffusion matrix  
\(
  \Gamma=\operatorname{diag}(\sigma_1,\sigma_2,\ldots,\sigma_n),\;
  \sigma_i>0,
\)  
satisfy conditions~(i)–(ii) of Theorem~\ref{the:smoothness}.  Hence, each process admits a transition probability that is smooth in all of its arguments. 
\end{remark}

Having established that the transition probability is sufficiently smooth, we now invoke Itô’s formula to express the differential of any smooth function of the stochastic process \(Z(t)\).

\begin{theorem}[Itô’s Formula {\citep{ito1951stochastic}}]
\label{the:ito}
Let \(p(z_{t_{1}},t_{1}\mid z_{t_{0}},t_{0})\) be a real‐valued, smooth function on \(z\in\mathbb{R}^n\). Then \(p(z_{t_{1}},t_{1}\mid z_{t_{0}},t_{0})\) 
satisfies an partial differential equation given by:
\begin{equation}
\label{eq:ito_formula}
dp(z_{t_{1}},t_{1}|z_{t_{0}},t_{0})=\left[\sum_{i}f_{i}\frac{\partial p}{\partial z_{t_{0}}^{i}}+\frac{1}{2}\sum_{i,j}(\Gamma\Gamma^{T})_{ij}\frac{\partial^{2}p}{\partial z_{t_{0}}^{i}\partial z_{t_{0}}^{j}}\right]dt+\sum_{i}\frac{\partial p}{\partial z_{t_{0}}^{i}}\left(\sum_{k}\Gamma_{ik}dW_{k}(t)\right)
\end{equation}
where $i\in[1,n]$ is the index of $z\in\mathbb{R}^{n}$, $k\in[1,l]$ is the index of Weiner process $dW(t)\in 
\mathbb{R}^{l}$.
\end{theorem}
According to the definition of \(\mathcal{L}\) (see Eq.~\eqref{eq:infinitesimal}), we must compute the expectation of the Itô differential in Eq.~\eqref{eq:ito_formula}.  Because for a Wiener process \(dW(t)\) we have \(\mathbb{E}[\,dW(t)\,]=0\), and since the first term in Eq.~\eqref{eq:ito_formula} is deterministic, it follows that
\begin{equation}
\mathbb{E}[dp(z_{t_{1}},t_{1}|z_{t_{0}},t_{0})]=\left[\sum_{i}f_{i}\frac{\partial p}{\partial z_{t_{0}}^{i}}+\frac{1}{2}\sum_{i,j}(\Gamma\Gamma^{T})_{ij}\frac{\partial^{2}p}{\partial z_{t_{0}}^{i}\partial z_{t_{0}}^{j}}\right]dt
\label{eq:inf_nomer}
\end{equation}
Submitting Eq.~\eqref{eq:inf_nomer} into Eq. \eqref{eq:infinitesimal}, the infinitesimal generator can be represented as:
\begin{equation}
    \mathcal{L}p(z_{t_{1}},t_{1}|z_{t_{0}},t_{0})=\sum_{i}f_{i}\frac{\partial p}{\partial z_{t_{0}}^{i}}+\frac{1}{2}\sum_{i,j}(\Gamma\Gamma^{T})_{ij}\frac{\partial^{2}p}{\partial z_{t_{0}}^{i}\partial z_{t_{0}}^{j}}
    \label{eq:infinitesimal_expression}
\end{equation}
Submitting Eq.~\eqref{eq:infinitesimal_expression} into Eq. \eqref{eq:kbe}, the KBE stated in Eq. \eqref{eq:kbe} can be written as a PDE in terms of time $t_{0}$ and state $z_{t_{0}}$. $p(z_{t_{1}},t_{1}|z_{t_{0}},t_{0})$ can be obtained by solving the PDE.
To emphasize the key role of the KBE in our methodology, we state it as a proposition.

\begin{proposition}
\label{prop:transition_kbe}
Based on Theorem~\ref{the:kbe}-\ref{the:ito}, under the assumptions of a Markov diffusion process with drift \(f(z,u)\) and diffusion \(\Gamma(z,u)\), the transition density 
\(p(z_{t_{1}},t_{1}\mid z_{t_{0}},t_{0})\) satisfies the KBE which is a PDE given by:
\begin{equation}
\partial_{t_{0}}p(z_{t_{1}},t_{1}\mid z_{t_{0}},t_{0})
\;+\underbrace{\;\sum_{i}f_{i}(z_{t_{0}},u_{t_{0}})\,\frac{\partial p}{\partial z_{t_{0}}^{i}}
\;+\;\tfrac12\sum_{i,j}(\Gamma\Gamma^{T})_{ij}(z_{t_{0}},u_{t_{0}})
\,\frac{\partial^{2}p}{\partial z_{t_{0}}^{i}\partial z_{t_{0}}^{j}}
\;}_{\mathcal{L}p(z_{t_{1}},t_{1}|z_{t_{0}},t_{0})}=\;0
\label{eq:kbe_pde}
\end{equation}
where the derivatives are taken with respect to the initial time \(t_{0}\) and initial state \(z_{t_{0}}\).
\end{proposition}

According to Eq. \eqref{eq:survivalpr}, survival probability $G(z_{t_{0}},t)$ and CDF of first-passage time ($F(z_{t_{0}},t)$) can be obtained by integrating $p(z_{t_{1}},t_{1}|z_{t_{0}},t_{0})$. By Theorem~\ref{the:smoothness}, $p(z_{t_{1}},t_{1}|z_{t_{0}},t_{0})$ is sufficiently smooth, differentiation and integration can be interchanged. Thus, this study integrates $p(z_{t_{1}},t_{1}|z_{t_{0}},t_{0})$ in Eq. \eqref{eq:kbe_pde} as follows:
\begin{subequations}
\begin{align}
\int_{\Omega}\partial_{t_{0}}p(z_{t_{1}},t_{1}\mid z_{t_{0}},t_{0})\,dz_{t_{1}}
  &=\partial_{t_{0}}\int_{\Omega}p(z_{t_{1}},t_{1}\mid z_{t_{0}},t_{0})\,dz_{t_{1}}
    =\partial_{t_{0}}G(z_{t_{0}},t_{1})
    \label{eq:integrateovertime}\\
\int_{\Omega}\mathcal{L}\,p(z_{t_{1}},t_{1}\mid z_{t_{0}},t_{0})\,dz_{t_{1}}
  &=\mathcal{L}\int_{\Omega}p(z_{t_{1}},t_{1}\mid z_{t_{0}},t_{0})\,dz_{t_{1}}
    =\mathcal{L}\,G(z_{t_{0}},t_{1})
    \label{eq:integrateoverstate}
\end{align}
\end{subequations}
For simplicity, the infinitesimal generator $\mathcal{L}$ is utilized to represent the PDE over the state $z_{t_{0}}$ in Eq.~\eqref{eq:integrateoverstate}.
Submitting Eqs.~\eqref{eq:integrateovertime} and \eqref{eq:integrateoverstate} into Eq.~\eqref{eq:kbe_pde} yields a closed‐form PDE for \(G(z_{t_{0}},t_{1})\), with terminal and absorbing boundary conditions inherited from its probabilistic definition Eqs.~\eqref{eq:survivalpr} and \eqref{eq:transition_absorbing}.  These observations are summarized below.
\begin{proposition}
Based on Remark~\ref{remark:smoothness_examples} and Proposition~\ref{prop:transition_kbe}, the survival probability \(G(z_{t_{0}},t_{1})\) satisfies the following boundary‐value problem:
\begin{enumerate}[(i)]
  \item \emph{Backward PDE:}
  \begin{equation}
    \partial_{t_{0}}G(z_{t_{0}},t_{1})
    +\sum_{i}f_{i}(z_{t_{0}},u_{t_{0}})\frac{\partial G}{\partial z_{t_{0}}^{i}}
    +\tfrac{1}{2}\sum_{i,j}\bigl(\Gamma\Gamma^{T}\bigr)_{ij}(z_{t_{0}},u_{t_{0}})
       \frac{\partial^{2}G}{\partial z_{t_{0}}^{i}\partial z_{t_{0}}^{j}}
    =0
    \label{eq:pde_survival}
  \end{equation}

  \item \emph{Initial (terminal) condition:}
  \begin{equation}
    G(z_{t_{1}},t_{1})
    =\mathbb{P}(T > t_{1}) = 1,
    \quad z_{t_{1}}\in\Omega
    \label{eq:boundary_1}
  \end{equation}

  \item \emph{Absorbing boundary condition:}
  \begin{equation}
    G(z_{t_{0}},t_1)
    = \int_{\Phi}p(z_{t_{1}},t_{1}\mid z_{t_{0}},t_{0})\,dz_{t_{1}}
    = 0,
    \quad z_{t_{0}}\in\Phi
    \label{eq:boundary_2}
  \end{equation}
\end{enumerate}

\noindent where \(\Omega\) is the safe set, \(\Phi\) its complement (the boundary set), and \(p\) the transition density. 
\end{proposition}

By solving the PDE in Eq. \eqref{eq:pde_survival} with its initial and boundary conditions, the distribution of the $G(z_{t_{0}},t_{1})$ can be solved. The CDF and probability density function (PDF) of the $T$ can be calculated as follows:
\begin{subequations}
\begin{equation}
    F(z_{t_{0}},t_{1})=1-G(z_{t_{0}},t_{1})
\end{equation}
\begin{equation}
    \rho_{T}(z_{t_{0}},t_{1})=\frac{\partial F(z_{t_{0}},t_{1})}{\partial t_{1}}=-\frac{\partial G(z_{t_{0}},t_{1})}{\partial t_{1}}
    \label{eq:pdf}
\end{equation}
\end{subequations}
To ensure that the survival‐probability PDE in Eq.~\eqref{eq:pde_survival} admits well‐posed, classical solutions—and to justify our use of standard numerical methods—we first recall the class of parabolic equations and cite the corresponding existence and uniqueness result.
\begin{definition}[Parabolic PDEs~\citep{friedman2008partial}]
A function \(u=u(t,x,y)\) satisfies a \emph{parabolic} PDE if it solves
\begin{equation}
    \frac{\partial u}{\partial t}-\left[a(x,y)\frac{\partial^{2}u}{\partial x^{2}}+2b(x,y)\frac{\partial^{2}u}{\partial x\partial y}+c(x,y)\frac{\partial^{2}u}{\partial y^{2}}+\textit{(lower order terms)}\right]=f(t,x,y)
    \label{eq:parabolic_pde}
\end{equation}
and the coefficient matrix
\(\begin{psmallmatrix}
a(x,y) & b(x,y) \\[0.5ex]
b(x,y) & c(x,y)
\end{psmallmatrix}\)
is uniformly positive (or negative) definite for all \((x,y)\) in the spatial domain.
\end{definition}

\begin{lemma}[Existence and Uniqueness for Parabolic PDEs~\citep{friedman2008partial}]
\label{lem:parabolic_existence}
Consider the parabolic PDE in Eq.~\eqref{eq:parabolic_pde} on a bounded domain \(\Psi\subset\mathbb{R}^2\) for \(t\in(0,\infty]\), with sufficiently smooth initial and boundary data.  If  
\begin{enumerate}[(i)]
  \item the functions \(a,b,c\) are continuous on \(\Psi\) and the matrix in the definition is uniformly definite, and  
  \item the source term \(f(t,x,y)\) and the initial/boundary data are sufficiently smooth,
\end{enumerate}
then there exists a unique solution \(u(t,x,y)\) that is continuous in time and twice continuously differentiable in space on \(\Psi\times(0,\infty]\).
\end{lemma}
By Lemma~\ref{lem:parabolic_existence}, Eqs.~\eqref{eq:kbe_pde} and \eqref{eq:pde_survival} are guaranteed to have unique, smooth solutions under our regularity assumptions.
\begin{remark}
For the parabolic PDE in question, analytic solutions exist only in special cases—namely, when the PDE has constant (or very simple) coefficients and admits straightforward boundary conditions (e.g., the classic heat equation on a regular domain) \citep{friedman2008partial}.  In most practical settings—where coefficients vary, nonlinear terms appear, or the spatial domain is irregular—one must resort to numerical methods (such as finite-difference, finite-element, or finite-volume schemes) to obtain approximate solutions \citep{leveque2007finite}.
\end{remark}

\section{Numerical solution schemes}
\label{sec:numerical_scheme}
This section presents the finite difference scheme employed to approximate the PDF and CDF of time of collision described by backward Kolmogorov PDE as Eq.~\eqref{eq:pde_survival} to Eq.~\eqref{eq:pdf}).  The PDE is discretized on a uniform grid in state and time space: at each time‐step, drift terms are handled with first‐order upwind differences, while diffusion terms use centered second‐differences.  Absorbing and far‐field Dirichlet boundary conditions are enforced at every iteration to update the survival probability.

\subsection{Spatial and Time Discretization}
Consider the $n$‐dimensional state vector \( Z = \bigl(z_{1},\,z_{2},\,\dots,\,z_{n}\bigr)\in \mathbb{R}^{n} \). For each state variable $z_m$ where $m \in \{1,\,2,\,\dots,\,n\}$, the spatial domain is discretized into uniformly spaced grid points as:
\begin{equation}
z_{m,\,i_{m}} = z_{m,\,\min} + i_{m}\,\Delta z_{m}
\end{equation}
where $z_{m,\,\min}$ and $z_{m,\,\max}$ denote the minimum and maximum bounds of the state dimension $z_m$, respectively. The index $i_m \in \{0,\,1,\,\dots,\,N_m\}$ specifies the discretization point, where $N_m$ is the total number of intervals in the $z_m$ dimension. The grid spacing is defined as:
\begin{equation}
\Delta z_{m} = \frac{z_{m,\,\max} - z_{m,\,\min}}{N_{m}}
\end{equation}
This discretization procedure is applied to each state variable independently to construct the full spatial grid. 

Thus, any grid‐point in $\mathbb{R}^{n}$ can be indexed by the multi‐index
\( \mathbf{i} = \bigl(i_{1},\,i_{2},\,\dots,\,i_{n}\bigr), 0 \le i_{m} \le N_{m}\text{ for each }m. \) A similar approach is adopted for time discretization, with uniform step size $\Delta t$ over the temporal domain:   
\(
  t_{\,\ell} = \ell \,\Delta t,\quad \ell=0,1,\dots,N_{t},
  \quad
  \Delta t = \frac{T_{\max}}{N_{t}}.
\)
Then the discrete approximation of the survival probability can be represented as the tensor form:
\begin{equation}
  \boldsymbol{\mathcal{G}}
  \;=\;
  \bigl[\,
    \mathcal{G}_{\,i_{1},\dots,i_{n},\ell}
  \bigr]_{%
      {\substack{0\le i_{m}\le N_{m}\\[2pt]0\le\ell\le N_{t}}}}
  \;\in\;
  \mathbb{R}^{(N_{1}+1)\times\cdots\times(N_{n}+1)\times(N_{t}+1)}
\end{equation}
whose entries are given by
\(
  \mathcal{G}_{\,i_{1},\dots,i_{n},\ell}
  \;:=\;
  G\bigl(z_{1,i_{1}},\,z_{2,i_{2}},\,\dots,\,z_{n,i_{n}};\,t_{\ell}\bigr)
\)
with the multi–index
\(\mathbf{i}=(i_{1},\dots,i_{n})\).

\subsection{Finite‐Difference Approximation}
Let $\sigma_{\,m}(z,t)$ be the diffusion coefficient in the $m$th state dimension.  For an interior grid-point $\mathbf{i}$ (i.e., $1 \le i_{m} \le N_{m}-1$ for all $m$), define the second-difference in coordinate $m$ by:
\begin{equation}
  d_{\,m,\ell}
  \;:=\;
  \frac{
    \mathcal{G}_{\,\mathbf{i}+\mathbf{e}_{m},\,\ell}
    -2\mathcal{G}_{\,\mathbf{i},\,\ell}
    +\mathcal{G}_{\,\mathbf{i}-\mathbf{e}_{m},\,\ell}}
       {(\Delta z_{m})^{2}}
  \label{eq:second_diff_m}
\end{equation}
where \(\mathbf{e}_{m}\) denotes the unit shift in the \(m\)-th direction and 
  $\mathbf{i}=(i_{1},\dots,i_{n})$. The discrete form of the diffusion term can be summarized as: 
\begin{equation}
  \mathsf{D}_{\,\mathbf{i},\ell}
  =\frac12
    \sum_{m=1}^{n}
      \bigl(\sigma_{\,m})^{2}\,
      d_{\,m,\ell}
  \label{eq:diffusion_total_general}
\end{equation}

Similarly, we let $f_{m,\,\ell}\bigl(z,t\bigr)$ be the $m$th component of the drift vector at state $z$ and time $t$.  At grid-point $\mathbf{i}$ and time-level $\ell$, set
\(
  f_{m,\,\ell} = f_{m,\,\ell}\bigl(z_{1,\,i_{1}},\,z_{2,\,i_{2}},\,\dots,\,z_{n,\,i_{n}};\,t_{\ell}\bigr).
\)
A first-order upwind approximation in coordinate $m$ is:
\begin{equation}
  a_{m,\,\ell}
  \;:=\;
  \begin{cases}
    \displaystyle
    \frac{f_{m,\,\ell}}
         {\Delta z_m}\,
    \Bigl(
      \mathcal{G}_{\,\mathbf{i},\ell}\;
      -\;
      \mathcal{G}_{\,\mathbf{i}-\mathbf{e}_m,\ell}
    \Bigr),
    & f_{m,\,\ell}\ge 0\\[1.4em]
    \displaystyle
    \frac{f_{m,\,\ell}}
         {\Delta z_m}\,
    \Bigl(
      \mathcal{G}_{\,\mathbf{i}+\mathbf{e}_m,\ell}\;
      -\;
      \mathcal{G}_{\,\mathbf{i},\ell}
    \Bigr),
    & f_{m,\,\ell}< 0
  \end{cases}
  \label{eq:upwind_m}
\end{equation}
Summing over $m$ yields the total drift term:
\begin{equation}
  \mathsf{A}_{\,\mathbf{i},\ell}
  \;=\;
  \sum_{m=1}^{n} a_{m,\ell}
  \label{eq:advection_total_general}
\end{equation}

\subsection{Boundary Conditions}
\label{sec:general_boundary_conditions}
As defined in the previous section, $\Phi \subset \mathbb{R}^{n}$ denotes the absorbing (collision) set and $\Omega \subset \mathbb{R}^{n}$ the safe set.  Numerically, the absorbing boundary condition (see Eq.~\eqref{eq:boundary_2}) is implemented via a Boolean mask on the $n$-dimensional grid: 
\[
  \mathrm{maskAbs}(i_{1},i_{2},\dots,i_{n})
  \;:=\;
  \begin{cases}
    1, 
      & (z_{1,\,i_{1}},\,z_{2,\,i_{2}},\,\dots,\,z_{n,\,i_{n}}) \in \Phi,\\
    0, 
      & \text{otherwise.}
  \end{cases}
\]
Whenever $\mathrm{maskAbs}(i_{1},\dots,i_{n})= 1$, the survival probability is set to zero at that grid point. The detailed algorithm is shown as 
\textbf{\textit{Algorithm 1}}.

\begin{algorithm}[H]
\caption{Finite‐Difference Method for the Survival‐Probability PDE}
\label{alg:survival_pde_clean}
\begin{enumerate}[1.]
  \item \textbf{Initialization.}  
    \begin{itemize}
      \item Set the space-grid limits $\{\,z_{m,\,\min},\,z_{m,\,\max}\}$ and mesh sizes $\{\Delta z_{m}\}$, with indices $i_{m}=0,\dots,N_{m}$ for each coordinate $m=1,\dots,n$.
      \item Set the time‐grid $\{\,t_{\ell}=\ell\,\Delta t : \ell=0,\dots,N_{t}\}$, where $\Delta t = T_{\max}/N_{t}$, \(\ell = 0\) corresponds to \(t = T_{\max}\) (the terminal, backward‐in‐time level).
      \item Initialize $\mathcal{G}_{\,\mathbf{i},0}$ by
      \[
        \mathcal{G}_{\,\mathbf{i},0}
        =
        \begin{cases}
          0, & (z^{1}_{i_{1}},\dots,z^{n}_{i_{n}})\in \Phi,\\
          1, & \text{otherwise},
        \end{cases}
      \]
      and set the initial index $\mathbf{i}^{0}$ for the chosen state $z_{0}$.
      \item Construct the Boolean mask $\mathrm{maskAbs}(\mathbf{i})$ for $\Phi$.
      \item Precompute, at each time level $\ell$ and grid point $\mathbf{i}$, the drift vector components $f_{m,\,\ell}$ and diffusion coefficients $\sigma_{\,m}$.
    \end{itemize}

  \item \textbf{Time‐Marching Loop.}  
    \begin{enumerate}[(a)]
      \item \emph{Compute Spatial Derivatives.}  
        For each interior multi‐index $\mathbf{i}$ (i.e.\ $1\le i_{m} \le N_{m}-1$ for all $m$), compute diffusion terms: $\mathsf{D}_{\,\mathbf{i},\ell}$ (see \ Eq.~\eqref{eq:diffusion_total_general}); compute drift terms: $\mathsf{A}_{\,\mathbf{i},\ell}$ (see \ Eq.~\eqref{eq:advection_total_general});

      \item \emph{Update Solution.}  
        \[
          \mathcal{G}_{\,\mathbf{i},\ell+1}
          \;=\;
          \mathcal{G}_{\,\mathbf{i},\ell}
          \;-\;\Delta t \,\bigl[\,
            \mathsf{A}_{\,\mathbf{i},\ell}
            \;+\;\mathsf{D}_{\,\mathbf{i},\ell}
          \bigr]
        \]

      \item \emph{Enforce Absorbing Boundary Conditions.}  
        \[
          \mathcal{G}_{\,\mathbf{i},\ell+1}
          = 0, if \, \mathrm{maskAbs}(\mathbf{i}) = 1
        \]

      \item \emph{Record Survival Value.}  
        \[
          g_{\mathrm{surv}}^{\,\ell+1} 
          = \mathcal{G}_{\,\mathbf{i}^{0},\ell+1}
        \]
    \end{enumerate}
\end{enumerate}
\end{algorithm}

\section{Experiments design and results analysis}
\label{sec:experiments_design}
To assess the proposed stochastic active‑safety framework, we construct two near‑collision scenarios—one for a ground vehicle and one for an aerial vehicle—each driven by a predefined control input. 
The backward‑PDE solver outlined in Section~\ref{sec:numerical_scheme} is then used to obtain the distribution of the SHF–TTC, \textit{i.e.}, the first‑passage time~\(T\).  Since every experiment is initialised at \(t=0\), the first‑passage time coincides with the SHF–TTC.  To validate these analytical results, we run Monte Carlo (MC) simulations under identical parameter settings, yielding an empirical first‑passage‑time distribution to benchmark against the theoretical solution~\citep{lamba2007adaptive}.  Supplementary case studies demonstrate vehicles governed by control laws, while a sensitivity analysis quantifies the influence of stochastic disturbances.  Finally, we compare the amortised computational cost of the PDE approach with that of the MC simulations.

\subsection{Ground‐vehicle example}
\label{sec:experiments_design_ground}
\begin{figure}[ht]
    \centering
    \begin{subfigure}[b]{0.49\textwidth}
        \centering
        \includegraphics[width=\linewidth]{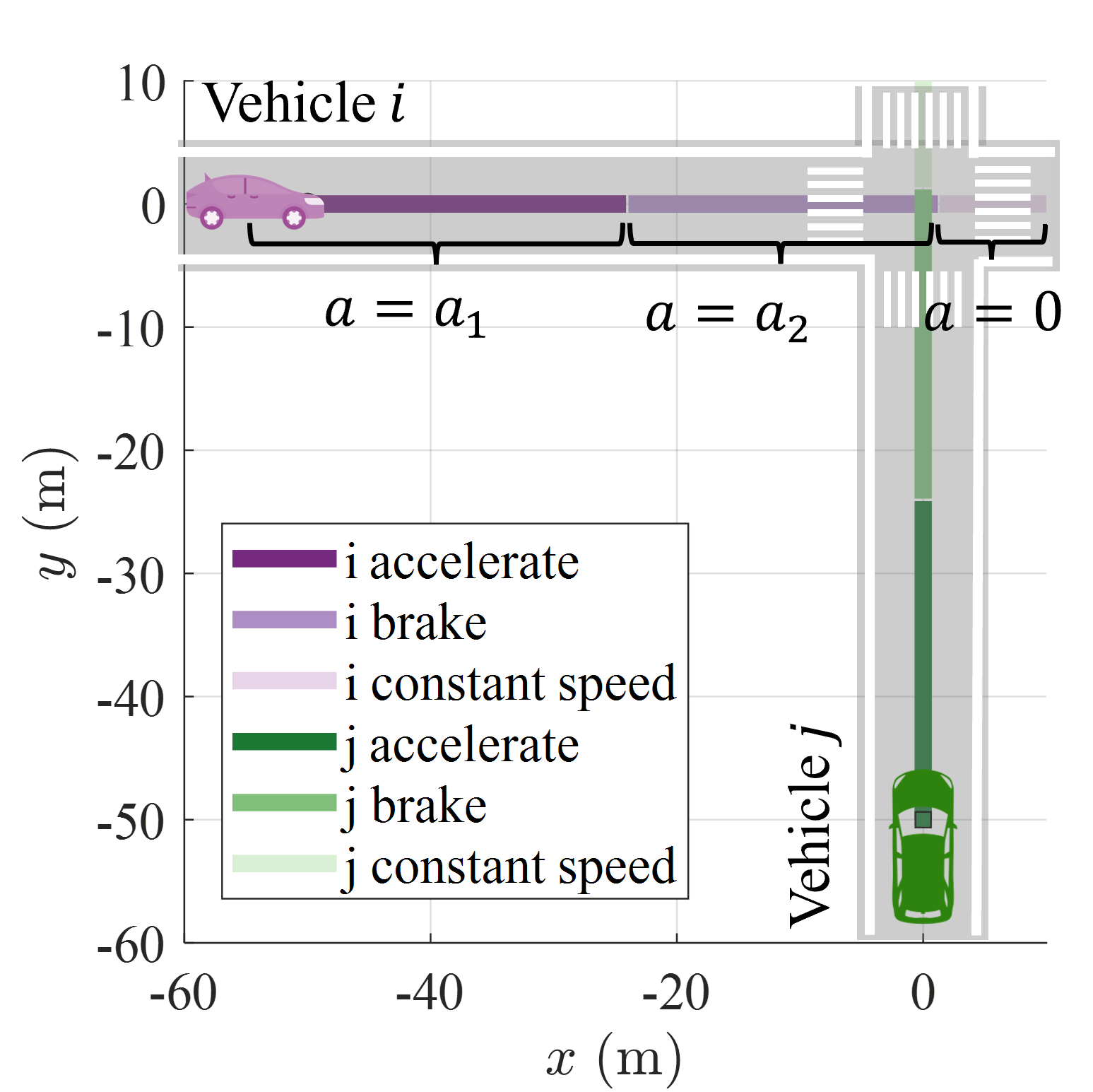}
        \caption{Ground vehicle}
        \label{fig:sce_bicycle}
    \end{subfigure}%
    \hfill
    \begin{subfigure}[b]{0.49\textwidth}
        \centering
        \includegraphics[width=\linewidth]{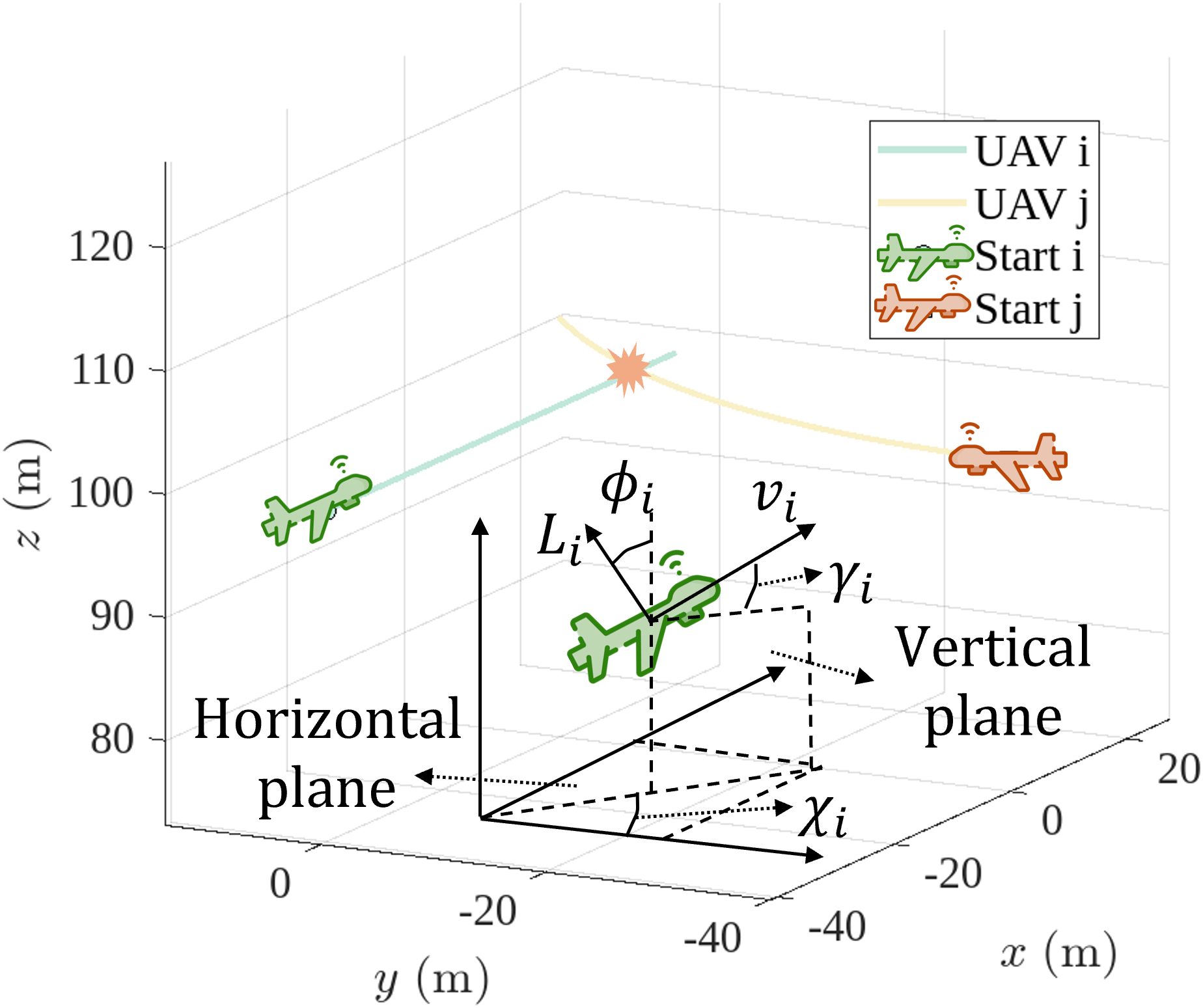}
        \caption{Flying vehicle}
        \label{fig:sce_uav}
    \end{subfigure}
    \caption{Scenario illustration.}
    \label{fig:scenario_illustration}
\end{figure}

As shown in Fig.~\ref{fig:sce_bicycle}, two ground vehicles, indexed by \(i\) and \(j\), approach an intersection from orthogonal legs. Vehicle \(i\) enters the yellow‐light dilemma zone and may potentially run the red light. Vehicle \(j\), on the cross street, is approaching the intersection facing a red light that is about to turn green. The longitudinal acceleration \(a_k(t)\) for \(k\in\{i,j\}\) is specified by the following piecewise profile.
\begin{equation}
  a_k(t) \;=\;
  \begin{cases}
    \;a_{1}, & 0 \le t < t_{1}\\[0.5em]
    \;a_{2}, & t_{1} \le t < t_{2}\\[0.5em]
    \;0, & t \ge t_{2}\,
  \end{cases}
\end{equation}
where \(a_{1}>0\) denotes the accelerating and \(a_{2}<0\) denotes the braking. Both vehicles maintain a constant heading (i.e., their steering angle remains zero).
The parameters and initial conditions for this ground‐vehicle scenario are summarized in Table~\ref{tab:sce_params_bicycle}.
\begin{table}[h]
\centering
\caption{Parameters for the ground vehicle scenario}
\label{tab:sce_params_bicycle}
\begin{tabular}{@{}c c?c c@{}}
\toprule
\textbf{Parameter} & \textbf{Value} & \textbf{Parameter} & \textbf{Value} \\ 
\midrule
\(\;v_i(0),v_j(0)\;\)            & \(15\;\mathrm{m/s}\)            & \(\;\theta_i(0),\theta_j(0)\;\)               & \(0,\pi/2\;\mathrm{rad}\)      \\
\(x_i(0),y_i(0)\)      & \(-50,\,0\;\mathrm{m}\)       & \(x_j(0),y_j(0)\)       & \(0,\,-50\;\mathrm{m}\)\\
\(\;r\;\)              & \(3\;\mathrm{m}\)               & \(\;a_{1}\;\) & \(3\;\mathrm{m/s^2}\) \\
\(\;a_{2}\;\) & \(-3.5\;\mathrm{m/s^2}\)   & \(\;t_{1}\;\) & \(1.5\;\mathrm{s}\)      \\
\(\;t_{2}\;\) & \(3\;\mathrm{s}\)        & \(\;\sigma_x\;\) & \(0.3\;\mathrm{m/\sqrt{s}}\) \\
\(\;\sigma_v\;\)       & \(0.4\;\mathrm{m/s^{3/2}}\)   & \(\;\sigma_\theta\;\)    & \(0.02\;\mathrm{rad/\sqrt{s}}\) \\
\(\;L\;\)       & \(2.8\;\mathrm{m}\)            & \(\;\sigma_y\;\)         & \(0.3\;\mathrm{m/\sqrt{s}}\)       \\
\bottomrule
\end{tabular}
\end{table}

Risk assessments based on predefined control
inputs might yield overly conservative TTC estimates or 
ignore feedback interactions, potentially masking
hazardous behaviors~\citep{zhang2025virtual,li2024beyond}.  
This study therefore embeds a velocity‑obstacle (VO)‑based
steering controller in the vehicle dynamics of
Eq.~\eqref{eq:rel_sde} as an example for further demonstration by extending the first‑passage formulation so that
all probabilities are conditioned on the VO control law of
\(Z(t)\)~\citep{wang2022velocity}. For simplicity, both vehicles maintain a constant acceleration of $a_2$. The control input is
$u(t)= \bigl[a_2,\delta_i(t),a_2,0\bigr]^{\!\top}$, where $\delta_i(t)$ is determined by the VO theory. $\delta_i(t)$ is defined as follows: 
\begin{equation}
\delta_i(t)
=\mathrm{sat}\!\Bigl(
  \arctan\!\bigl(\tfrac{L\,\omega_{\mathrm{des}}(t)}{v_i(t)}\bigr),
  -\,\delta_{\max},\,\delta_{\max}
\Bigr)
    \label{eq:ground_controller}
\end{equation}
where $\omega_{\mathrm{des}}(t) = k_{g}\,\Delta\psi(t)$ denotes the desired yaw-rate, $\delta_{\max}$ is the maximum steering angle, $k_{g}$ is the controller coefficient. $\Delta\psi(t)$ denotes the signed angular deflection that VO controller must apply to the current relative-velocity direction to avoid the collision. $\Delta\psi(t)$ is defined as:
$\Delta\psi(t)
= \operatorname{sgn}\bigl(\psi_v-\psi_p\bigr)\,\operatorname{max}\bigl((|\psi_v-\psi_p|-\phi),0\bigr)$, where $\phi=\arcsin\!\Bigl(\tfrac{r}{\sqrt{(x_i-x_j)^2+(y_i-y_j)^2}}\Bigr)$ is the VO cone half-angle, $\psi_p = \arctan2(y_i-y_j,x_i-x_j)$ the bearing of the relative position,
$\psi_v = \arctan2\bigl(v_i\sin\theta_i - v_j\sin\theta_j,\;v_i\cos\theta_i - v_j\cos\theta_j\bigr)$ the bearing of the relative velocity.
A suitable choice of parameters is given in Table~\ref{tab:params_vo}.

\begin{table}[h]
\centering
\caption{VO‑based steering parameters for two scenarios}
\label{tab:params_vo}
\begin{tabular}{@{}c c?c c@{}}
\toprule
\textbf{Parameter}      & \textbf{Value}         & \textbf{Parameter}    & \textbf{Value}        \\ 
\midrule
\(\delta_{\max}\)       & \(0.4\;\mathrm{rad}\)  & \(k_{g}\)          & \(0.8\)\\[0.4em]
\(\phi_{\max}\)       & \(0.4\;\mathrm{rad}\)  & \(k_{f}\)          & \(0.8\)        \\
\bottomrule
\end{tabular}
\end{table}
Table~\ref{tab:params_numerical_bicycle} summarizes the numerical (algorithmic) parameters used in the finite‐difference implementation of the backward Kolmogorov PDE.  These values ensure that the CFL condition for upwind advection and diffusion terms is satisfied~\citep{de2013courant}, while providing sufficient resolution to capture collision dynamics.
The initial state
\(Z(0) = [\,x_i(0) - x_j(0),\; y_i(0) - y_j(0),\; v_i(0) - v_j(0),\; \theta_i(0)- \theta_j(0)\,]^\top = [\,-50,\; 50,\; 0,\; -\pi/2\,]^\top\)
lies well within the chosen state‐space bounds, ensuring that the “point of interest” is included.  Moreover, because absorbing boundary conditions must be applied on the collision set, the spatial domain in the \(x\)‐ and \(y\)‐directions is extended sufficiently far beyond the collision radius~\citep{redner2001guide}.  That explains why the \(x,y\) ranges are chosen larger than the ranges for \(v\) and \(\theta\).

\begin{table}[h]
\centering
\caption{Numerical‐scheme parameters for the ground vehicle scenario}
\label{tab:params_numerical_bicycle}
\begin{tabular}{@{}c c?c c@{}}
\toprule
\textbf{Parameter}           & \textbf{Value}  & \textbf{Parameter}   & \textbf{Value} \\ 
\midrule
\(\Delta t\)                 & \(0.01\) s      & \(N_{x}\)            & \(350\)        \\
\(T_{\max}\)                 & \(4\) s         & \(N_{y}\)            & \(350\)        \\
\((z_{x,\,min},z_{x,\,max})\)                    & \((-130,0)m\)         & \(N_{v}\)            & \(20\)         \\
\((z_{y,\,min},z_{y,\,max})\)               & \((0,130)m\)        & \(N_{\theta}\)       & \(20\)         \\
\((z_{\theta,\,min},z_{\theta,\,max})\)               & \((-\pi/2-0.1,-\pi/2+0.1)rad\)        & \((z_{v,\,min},z_{v,\,max})\)       & \((-0.1,0.1)m/s\)         \\
\bottomrule
\end{tabular}
\end{table}

\subsection{Flying‐vehicle example}
As shown in Fig.~\ref{fig:sce_uav}, two small fixed‐wing flying vehicles, indexed by \(i\) (eastbound) and \(j\) (northbound‐then-merging), cruise at the same flight‐level and true air speed.  
Vehicle \(i\) maintains straight‐and‐level flight along the \(+x\) axis with zero bank.  
Vehicle \(j\) starts south of the merge point and executes a single, constant‐bank turn of magnitude \(\phi_{b}\) for \(t_{b}\) seconds.
The longitudinal thrust commands are set equal to the steady drag \(D(v)\), so speed remains almost constant and the closing dynamics are governed primarily by the heading change of vehicle \(j\). The profile of the control inputs is described as follows:
\begin{equation}
I_k(t)=D\bigl(v_k(t)\bigr), 
\quad
\gamma_k(t)=0,
\qquad
\phi_i(t)\equiv0,
\qquad
\phi_j(t)=
\begin{cases}
\;\phi_{b}, & 0\le t<t_{b},\\[4pt]
\;0, & t\ge t_{b}
\end{cases}    
\end{equation}
where \(k\in\{i,j\}\) denotes the vehicle set. Table~\ref{tab:sce_params_flying_merge} summarizes the parameters of the flying vehicle scenario. Table~\ref{tab:params_numerical_flying} presents the parameters of the finite-difference solver for the flying vehicle scenario.
Applying the same VO‑based avoidance methodology as in the ground‑vehicle case, we set \(
  u(t)
  = 
  \bigl[
     D(v_i(t)),\;
    \phi_i(t),\;
    D(v_j(t)),\;0
  \bigr]
\), $\phi_i(t)=\operatorname{sat}\!\Bigl(
  \arctan\!\tfrac{v_i(t)\,\omega_{\rm des}(t)}{g},\,-\phi_{\max},\,\phi_{\max}
\Bigr)$,
where
$\omega_{\rm des}(t)=k_f\,\Delta\psi(t)$,
and \(\Delta\psi(t)\) is defined as in Section~\ref{sec:experiments_design_ground}.  
Vehicle \(j\) holds straight flight (\(\phi_j\equiv0\)) and both craft maintain level flight (\(\gamma\equiv0\)). A suitable choice of $k_f$ and $\phi_{\max}$ is given in Table~\ref{tab:params_vo}.

\begin{table}[h]
\centering
\caption{Parameters for the flying-vehicle merge scenario}
\label{tab:sce_params_flying_merge}
\begin{tabular}{@{}c c?c c@{}}
\toprule
\textbf{Parameter} & \textbf{Value} & \textbf{Parameter} & \textbf{Value} \\
\midrule
\(v_i(0),v_j(0)\)        & \(20\;\mathrm{m/s}\)            & \(\gamma_i(0),\gamma_j(0)\)      & \(0\;\mathrm{rad}\) \\
\(x_i(0),y_i(0),z_i(0)\) & \(-25,\,0,\,100\;\mathrm{m}\) & \(x_j(0),y_j(0),z_j(0)\) & \(0,\,-25,\,100\;\mathrm{m}\) \\
\(\chi_i(0),\chi_j(0)\)  & \(0,\;\pi/2\;\mathrm{rad}\)      & \(m_i,m_j\)                     & \(13\;\mathrm{kg}\) \\
\(S\)          & \(0.5\;\mathrm{m^2}\)           & \(\rho\)           & \(1.225\;\mathrm{kg/m^3}\) \\
\(C_D\)              & \(0.03\)                  & \(r\)        & \(5\;\mathrm{m}\) \\
\(\phi_{b}\)   & \(35^{\circ}\)                   & \(t_{b}\)             & \(2\;\mathrm{s}\) \\
\(C_{L,i}\)       & \(\approx1.04\)       & \(C_{L,j}\)                           & \(\approx1.27\) \\
\(\sigma_x,\sigma_y,\sigma_z\) & \(0.5\;\mathrm{m/\sqrt{s}}\) & \(9\)                    & \(9.81\;\mathrm{m/s^{2}}\) \\
\(\sigma_v,\sigma_\gamma\)        & \(0\;\mathrm{rad/\sqrt{s}}\)  & \(\sigma_\chi\)                 & \(0.08\;\mathrm{rad/\sqrt{s}}\) \\
\bottomrule
\end{tabular}
\end{table}

\begin{table}[h]
\centering
\caption{Numerical‐scheme parameters for the flying vehicle scenario}
\label{tab:params_numerical_flying}
\begin{tabular}{@{}c c?c c@{}}
\toprule
\textbf{Parameter}           & \textbf{Value}  & \textbf{Parameter}   & \textbf{Value} \\ 
\midrule
\(\Delta t\)                 & \(0.002\) s      & \(N_{x}\)            & \(300\)        \\
\(T_{\max}\)                 & \(2\) s         & \(N_{y}\)            & \(300\)        \\
\((z_{x,\,min},z_{x,\,max})\)                    & \((-60,0)m\)         & \(N_{z}\)            & \(20\)         \\
\((z_{y,\,min},z_{y,\,max})\)               & \((0,60)m\)        & \(N_{\chi}\)       & \(20\)         \\
\((z_{z,\,min},z_{z,\,max})\)               & \((-0.1,0.1)m\)        & \((z_{\chi,\,min},z_{\chi,\,max})\)       & \((-\pi/2-0.1,-\pi/2+0.1)\)rad         \\
\bottomrule
\end{tabular}
\end{table}

\subsection{Results analysis}
\label{sec:results-analysis}
\begin{figure}[ht]
    \centering
    \begin{subfigure}[b]{0.43\textwidth}
        \centering
        \includegraphics[width=\linewidth]{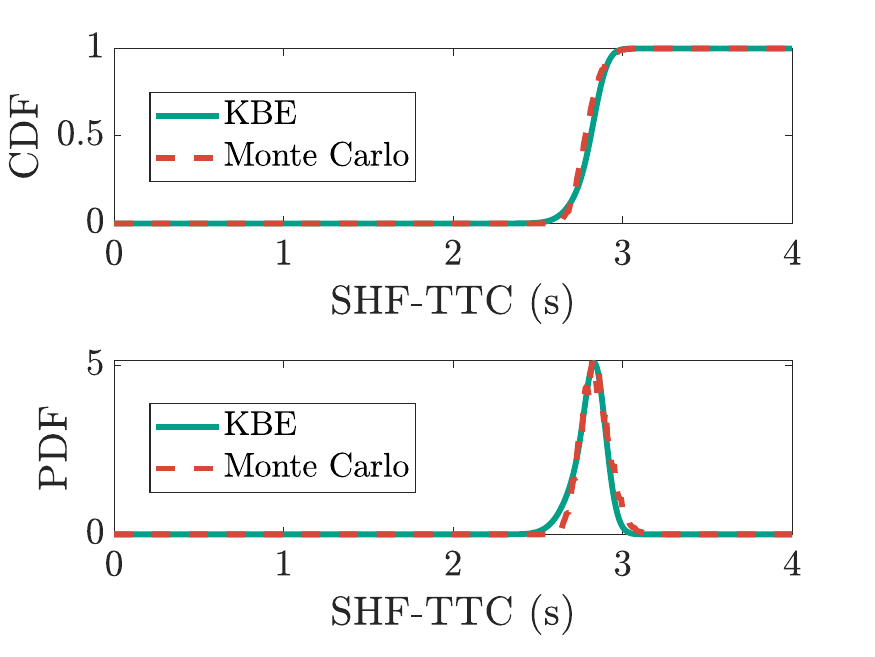}
        \caption{Ground vehicle}
        \label{fig:cdf_ground}
    \end{subfigure}%
    \hfill
    \begin{subfigure}[b]{0.43\textwidth}
        \centering
        \includegraphics[width=\linewidth]{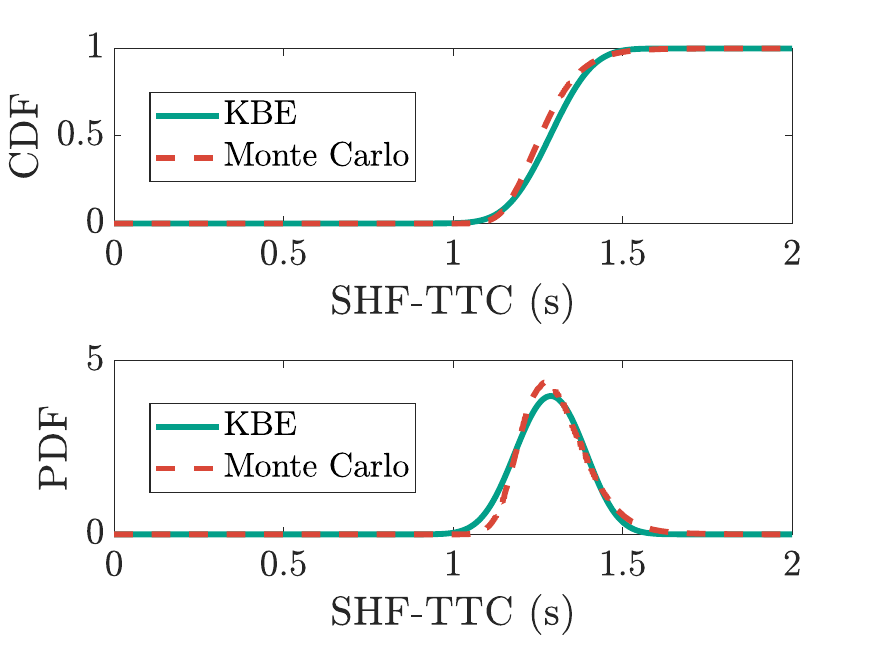}
        \caption{Flying vehicle}
        \label{fig:cdf_flying}
    \end{subfigure}
    \caption{Comparision of SHF-TTC dsitributions obtained from MC simulation and KBE.}
    \label{fig:cdf_compare}
\end{figure}

\begin{figure}[ht]
    \centering
    \begin{subfigure}[b]{0.43\textwidth}
        \centering
        \includegraphics[width=\linewidth]{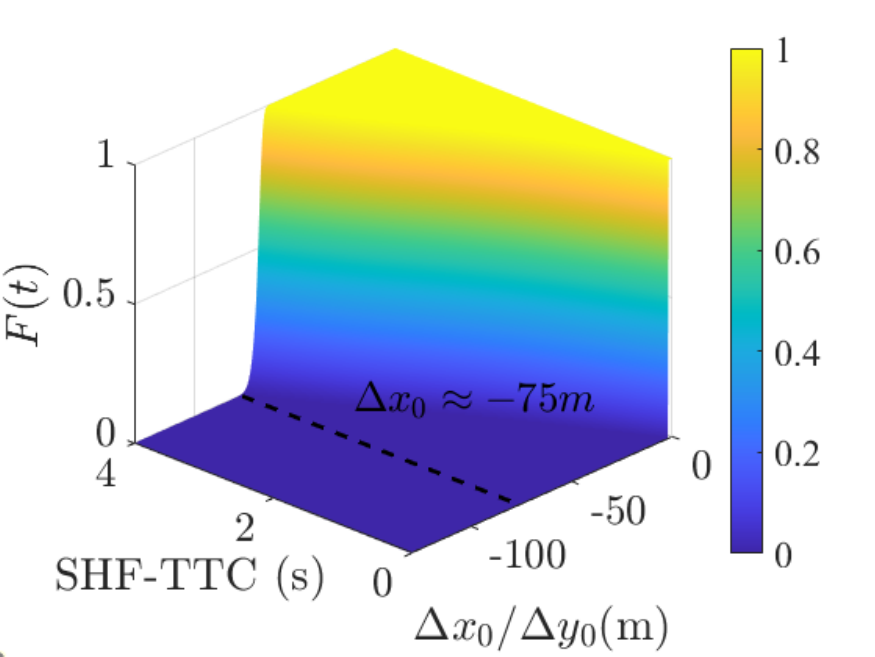}
        \caption{SHF-TTC CDF for \(\Delta x_0\in[-130,0]\)}
        \label{fig:cdf_x_1_ground}
    \end{subfigure}%
    \hfill
    \begin{subfigure}[b]{0.43\textwidth}
        \centering
        \includegraphics[width=\linewidth]{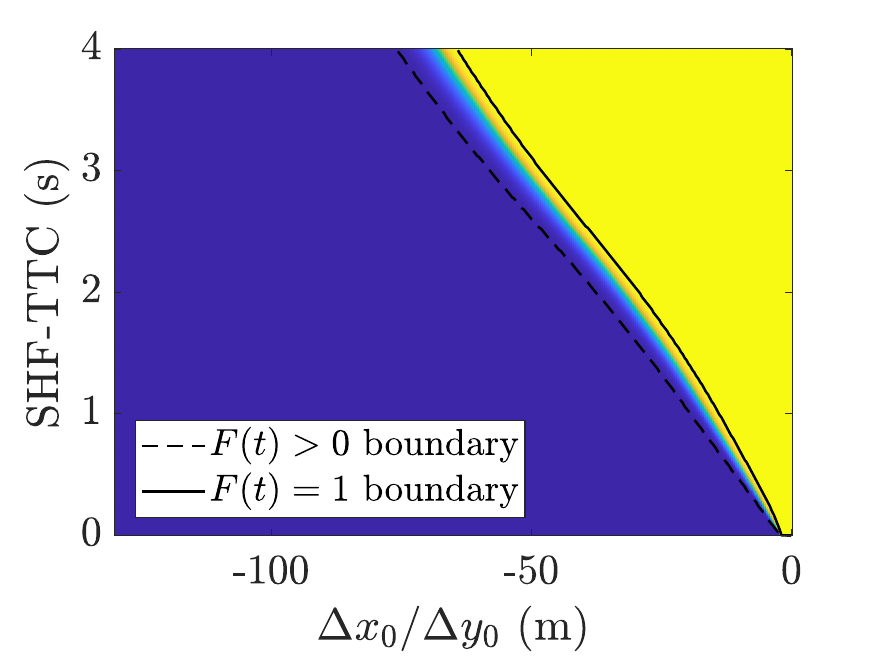}
        \caption{SHF-TTC CDF top view}
        \label{fig:cdf_x_2_ground}
    \end{subfigure}
    \caption{SHF-TTC distributions for the ground vehicle scenario over the initial state grid \(\Delta x_0\in[-130,0]\).}
    \label{fig:cdf_x_ground}
\end{figure}

\begin{figure}[ht]
    \centering
    \begin{subfigure}[b]{0.43\textwidth}
        \centering
        \includegraphics[width=\linewidth]{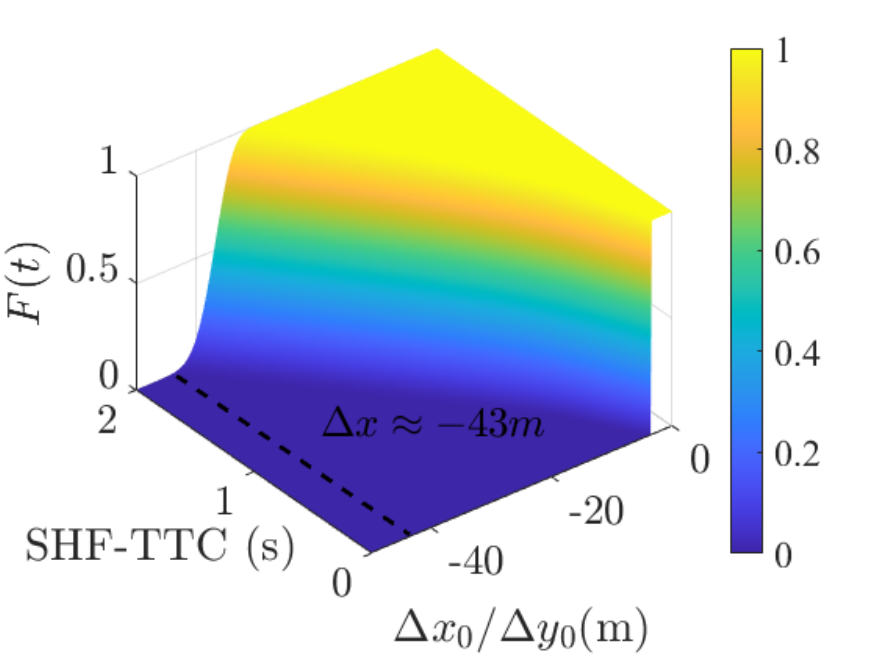}
        \caption{SHF-TTC CDF for \(\Delta x_0\in[-50,0]\)}
        \label{fig:cdf_x_1_flying}
    \end{subfigure}%
    \hfill
    \begin{subfigure}[b]{0.43\textwidth}
        \centering
        \includegraphics[width=\linewidth]{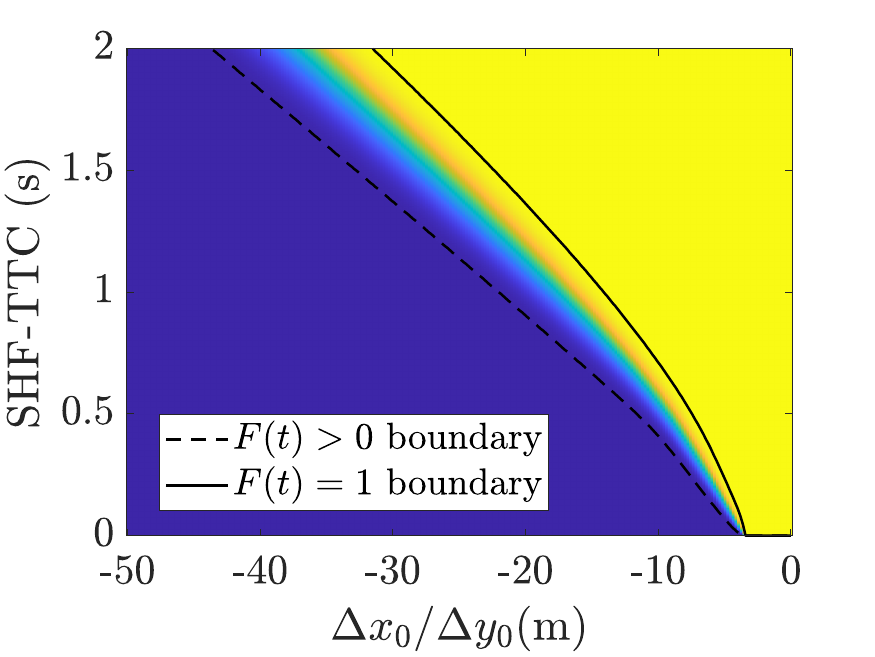}
        \caption{SHF-TTC CDF top view}
        \label{fig:cdf_x_2_flying}
    \end{subfigure}
    \caption{SHF-TTC distributions for the flying vehicle scenario over the initial state grid \(\Delta x_0\in[-50,0]\).}
    \label{fig:cdf_x_flying}
\end{figure}

\begin{figure}[!ht]
    \centering
    \begin{subfigure}[b]{0.43\textwidth}
        \centering
        \includegraphics[width=\linewidth]{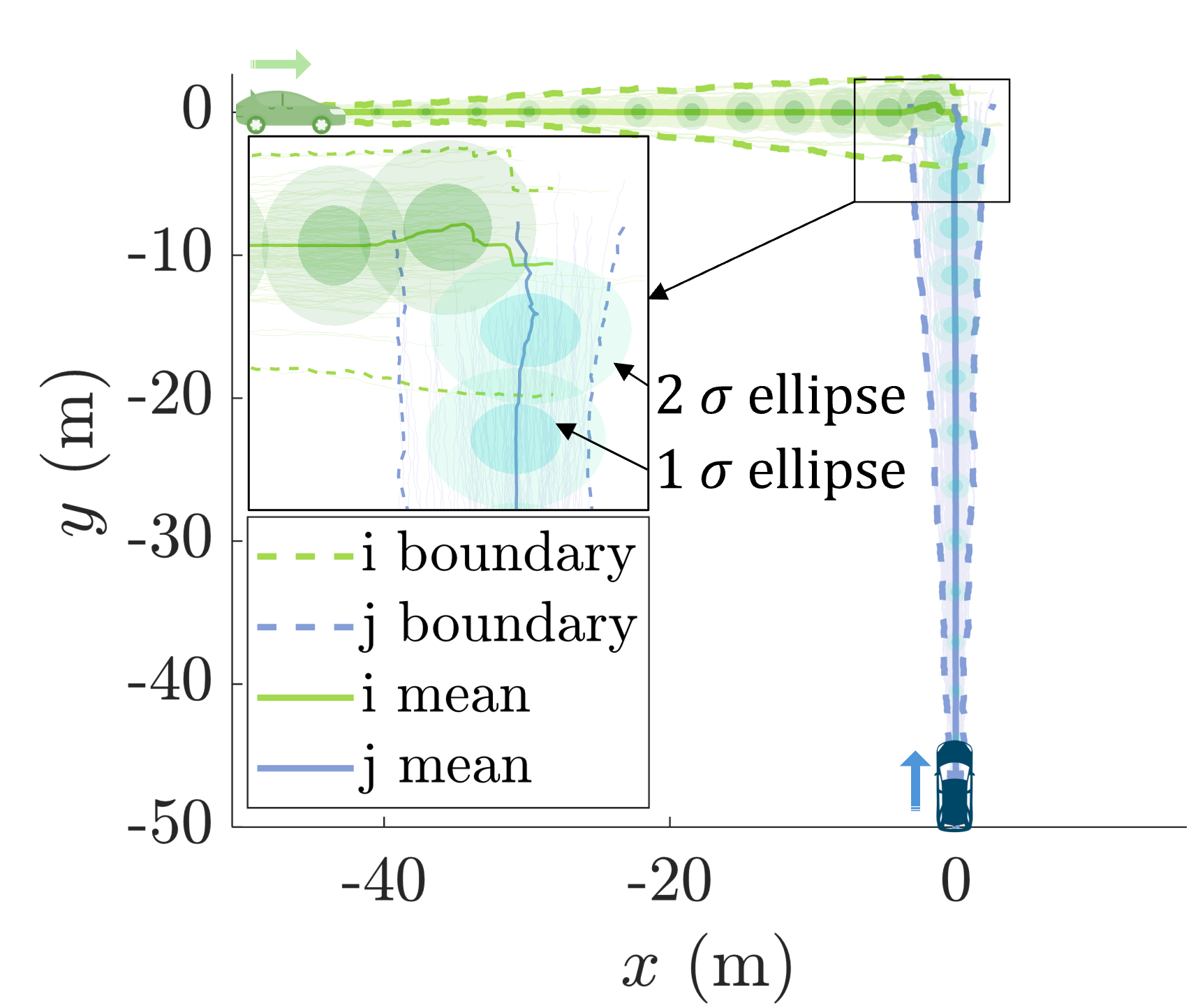}
        \caption{Ground vehicle}
        \label{fig:tra_ground}
    \end{subfigure}%
    \hfill
    \begin{subfigure}[b]{0.43\textwidth}
        \centering
        \includegraphics[width=\linewidth]{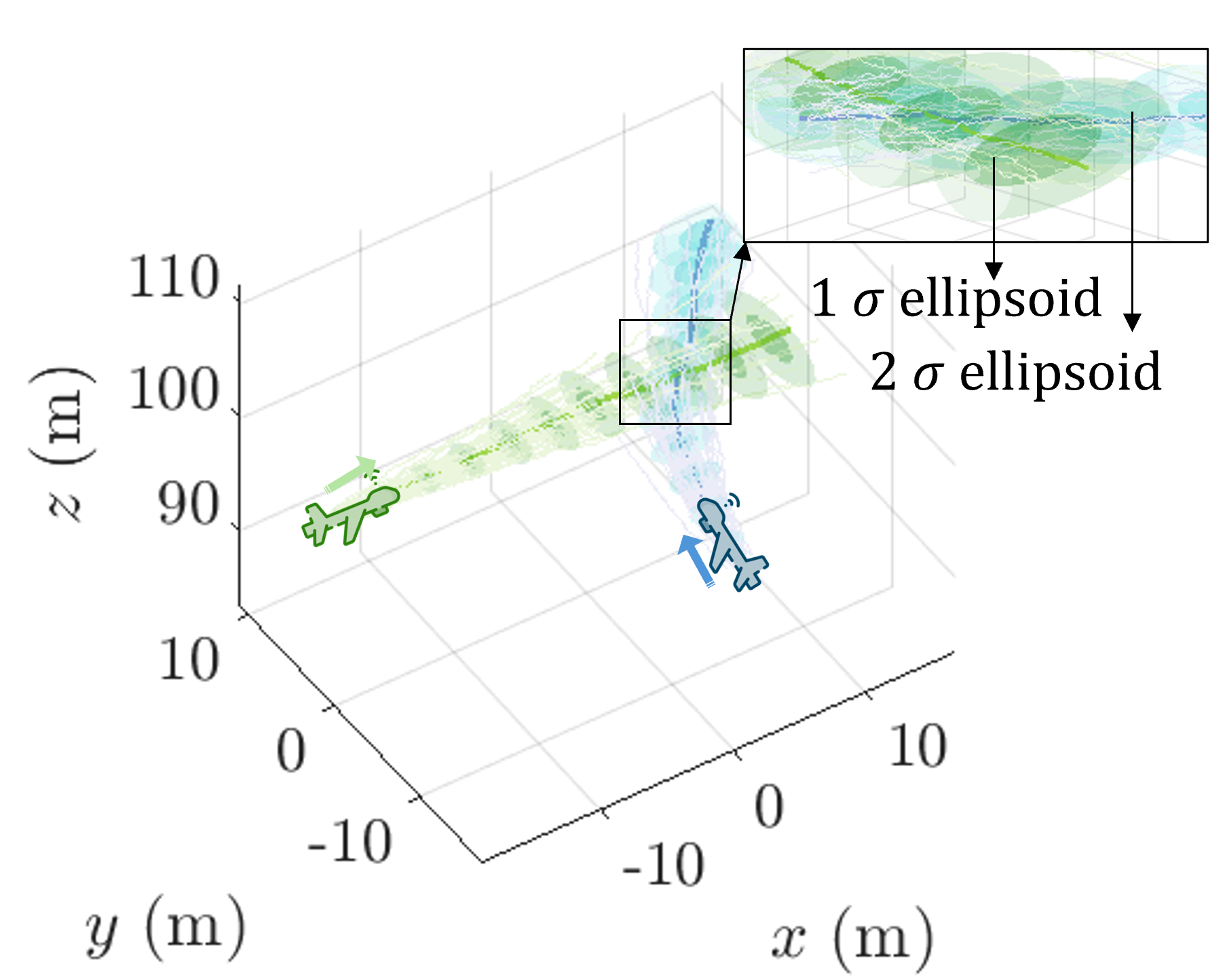}
        \caption{Flying vehicle}
        \label{fig:tra_flying}
    \end{subfigure}
    \caption{Visualization of the sample trajectories with predefined control inputs.}
    \label{fig:tra}
\end{figure}

Following standard practice in traditional SSM studies, we first evaluate the proposed analytical framework under predefined control inputs, as illustrated in Figs.~\ref{fig:cdf_compare}-\ref{fig:tra}. Fig.\ref{fig:cdf_compare} compares the SHF-TTC CDFs obtained from 10,000 MC trajectories with those generated by solving the KBE, using the initial conditions specified in Tables~\ref{tab:sce_params_bicycle} and~\ref{tab:sce_params_flying_merge}. For consistency, the initial states, noise scales, and time step sizes in the MC simulations are aligned with those used in the KBE experiments. In both ground and flying vehicle scenarios, the empirical CDFs from the MC simulations and the KBE solutions are nearly identical. Their corresponding PDFs also share the same mode and exhibit similar tail behavior.
Discrepancies are slightly larger for the flying case because its
noise scales ($\sigma_{x,y,z,\chi}$ in
Table~\ref{tab:sce_params_flying_merge}) exceed those of the ground
scenario, thereby amplifying MC sampling error.
Numerically, the flying example yields
$\mu_{\text{KBE}} = 1.286$\,s, $\sigma_{\text{KBE}} = 0.083$\,s,
versus $\mu_{\text{MC}} = 1.270$\,s, $\sigma_{\text{MC}} = 0.096$\,s.
For the ground vehicle we obtain
$\mu_{\text{KBE}} = 2.806$\,s, $\sigma_{\text{KBE}} = 0.068$\,s,
and $\mu_{\text{MC}} = 2.791$\,s, $\sigma_{\text{MC}} = 0.081$\,s,
all well within the 95\,\% MC confidence bands.

Figs.~\ref{fig:cdf_x_ground} and~\ref{fig:cdf_x_flying} plot SHF-TTC CDFs
computed with the KBE for multiple initial states drawn from the grids in
Tables~\ref{tab:params_numerical_bicycle} and~\ref{tab:params_numerical_flying}. In the figures, the $x$ axis label ($\Delta x_0, \Delta y_0$) denotes the initial relative position of the two vehicles. For simplicity, this section uses equal values for $\Delta x_0$ and $\Delta y_0$ for visualization.
Fig.~\ref{fig:cdf_x_1_ground} and  
Fig.~\ref{fig:cdf_x_2_ground} reveal that the gap between
the $F(t)=0$ and $F(t)=1$ levels widens as the initial distance
grows, indicating that the variance of the SHF--TTC increases
accordingly. Such variance growth is consistent with the
linear‐in‐time dispersion characteristic of a Wiener
process~\citep{oksendal2013stochastic}.
In Figs.~\ref{fig:cdf_x_1_ground} and~\ref{fig:cdf_x_1_flying}, the dotted
line marks the farthest slice for which $F(t)=0$ over
$t\le T_{\max}$ indicates zero collision risk within the chosen time
horizon.
Extending the analysis to larger initial distances would require a wider grid
and a longer $T_{\max}$.
MC simulations confirm that at the maximum distance
(approximately $\Delta x_0=-75$\,m in the ground vehicle scenario and $\Delta x_0=-43$\,m in the flying vehicle scenario) the collision probability remains zero in the
given time horizon $T_{\max}$.


Fig.~\ref{fig:tra} visualizes 200 randomly sampled MC simulation trajectories for each scenario
together with their $1\sigma$ and $2\sigma$ envelopes.
The $1\sigma$ ellipse (ground) or ellipsoid (flying) encloses one
standard deviation about the ensemble mean; the $2\sigma$ contour extends
to two.
Both ensembles display the expected spread: trajectories
increasingly deviate from the mean path, which itself tracks the
deterministic drift.
This behaviour echoes the variance trends in the CDFs and further
supports the agreement between KBE and MC results.

\begin{figure}[ht]
    \centering
    \begin{subfigure}[b]{0.43\textwidth}
        \centering
        \includegraphics[width=\linewidth]{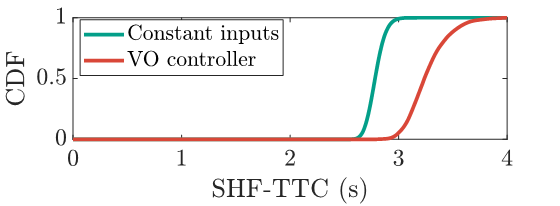}
        \caption{Ground vehicle}
        \label{fig:cdf_bicycle_close_open}
    \end{subfigure}%
    \hfill
    \begin{subfigure}[b]{0.43\textwidth}
        \centering
        \includegraphics[width=\linewidth]{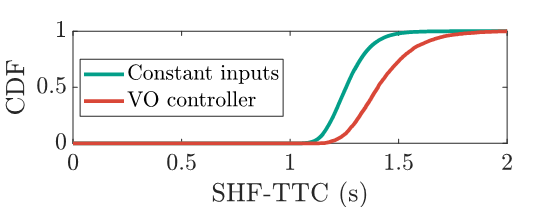}
        \caption{Flying vehicle}
        \label{fig:cdf_flying_close_open}
    \end{subfigure}
    \caption{Comparison of the SHF-TTC distribution between predefined inputs and VO controller.}
    \label{fig:cdf_close_open}
\end{figure}

\begin{figure}[!ht]
    \centering
    \begin{subfigure}[b]{0.43\textwidth}
        \centering
        \includegraphics[width=\linewidth]{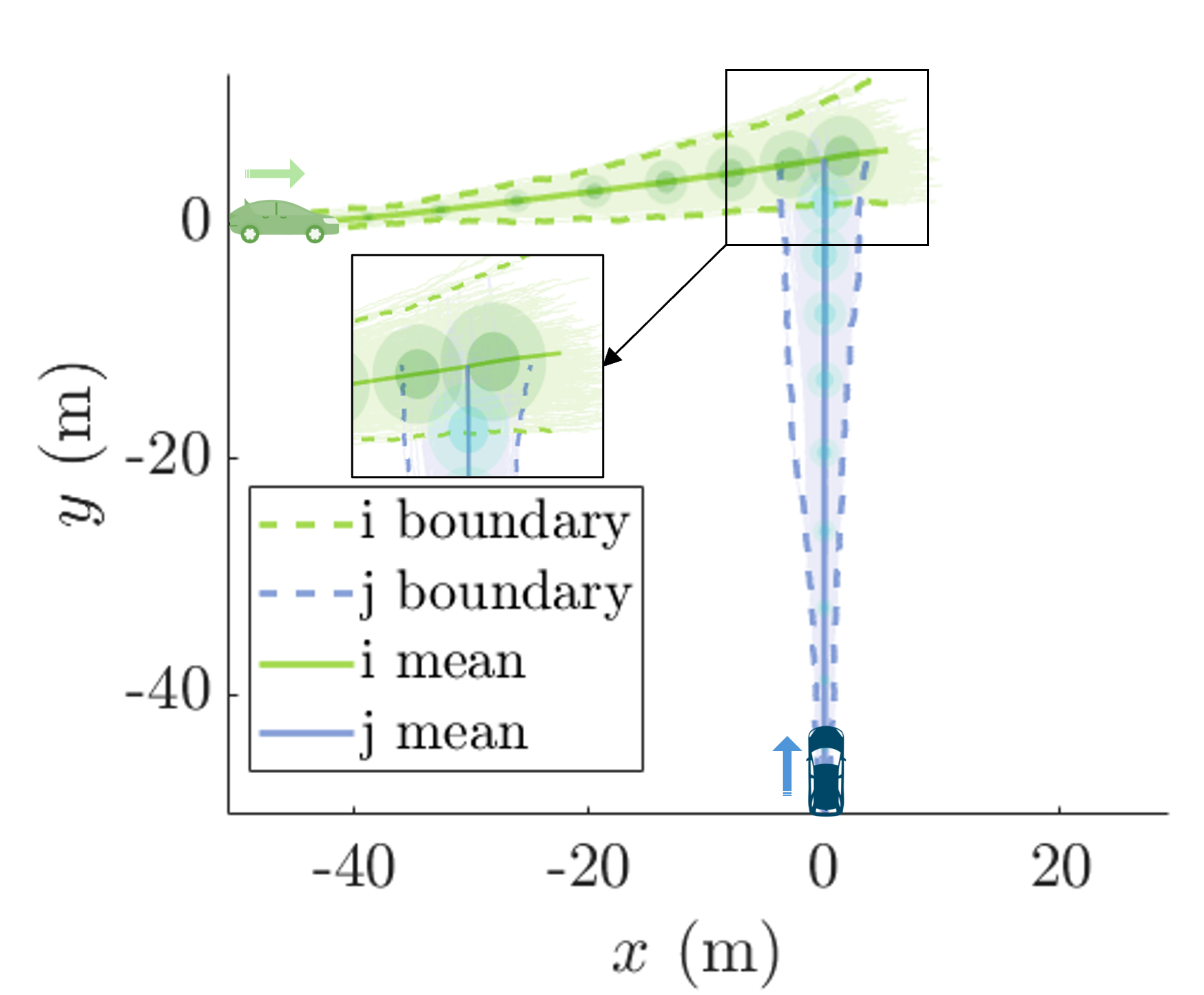}
        \caption{Ground vehicle}
        \label{fig:tra_ground_close}
    \end{subfigure}%
    \hfill
    \begin{subfigure}[b]{0.43\textwidth}
        \centering
        \includegraphics[width=\linewidth]{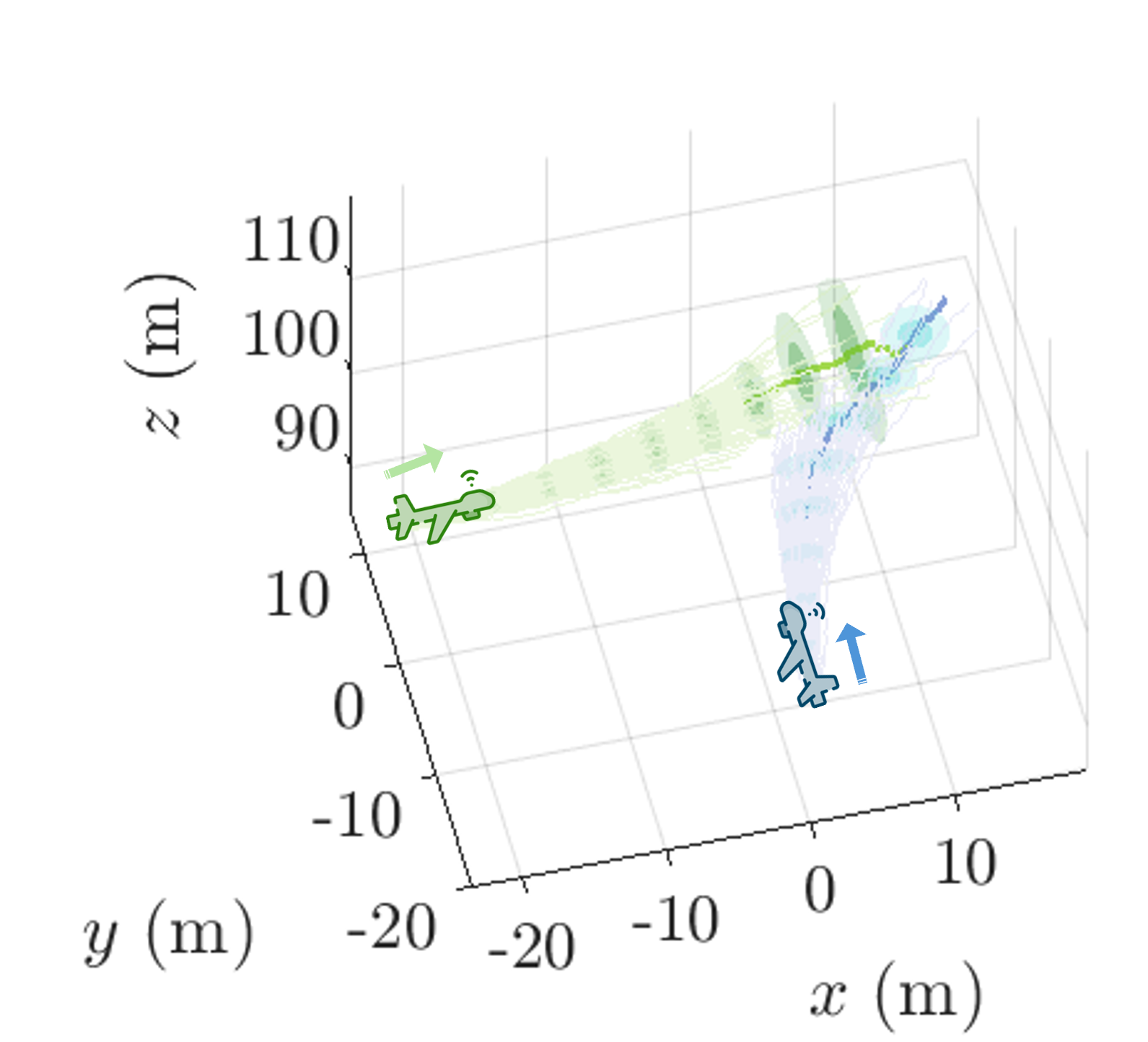}
        \caption{Flying vehicle}
        \label{fig:tra_flying_close}
    \end{subfigure}
    \caption{Visualization of the sample trajectories with VO controller.}
    \label{fig:tra_close}
\end{figure}

\begin{figure}[!ht]
    \centering
    \begin{subfigure}[b]{0.43\textwidth}
        \centering
        \includegraphics[width=\linewidth]{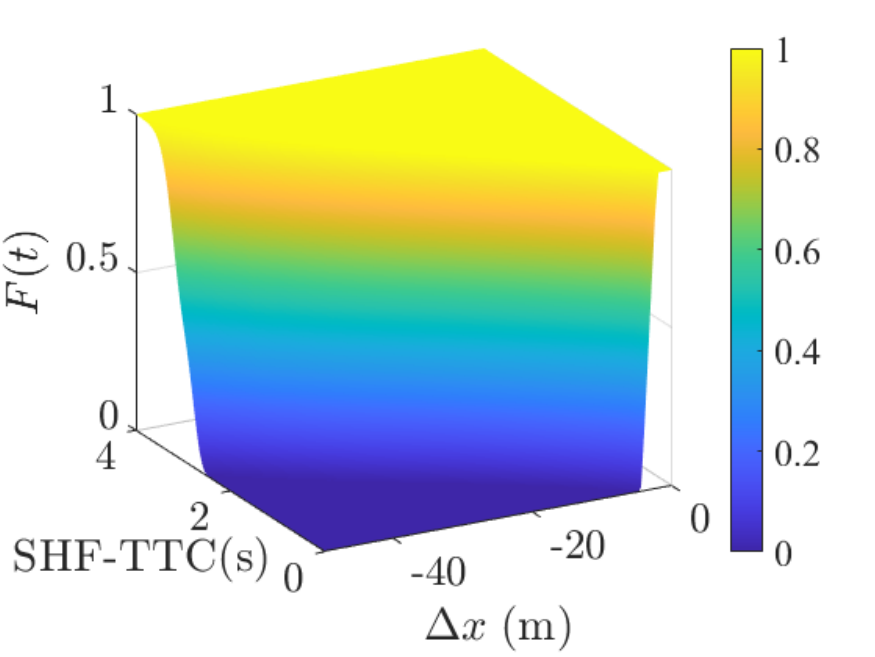}
        \caption{Ground vehicle}
        \label{fig:ground_rolling_time_cdf}
    \end{subfigure}%
    \hfill
    \begin{subfigure}[b]{0.43\textwidth}
        \centering
        \includegraphics[width=\linewidth]{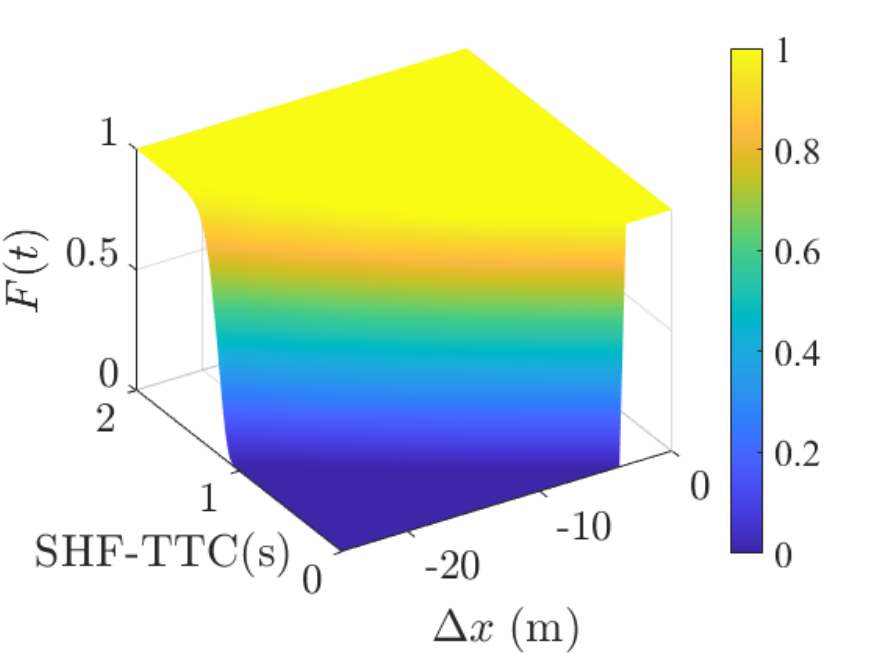}
        \caption{Flying vehicle}
        \label{fig:flying_rolling_time_cdf}
    \end{subfigure}
    \caption{SHF-TTC CDFs over the rolling evaluation horizon with VO controller.}
    \label{fig:rolling_time_cdf}
\end{figure}

Fig.~\ref{fig:cdf_close_open} contrasts the SHF–TTC CDFs obtained with a predefined input against those produced by the VO controller for both ground and aerial vehicles.  In every case, the VO controller curve shifts toward larger TTC values and exhibits a noticeably broader spread.  The increased dispersion stems from the VO controller’s ability to postpone the time‑to‑collision, giving Wiener perturbations a longer horizon over which to accumulate.  Trajectory ensembles in Fig.~\ref{fig:tra_close} reinforce this interpretation. To assess the analytical framework in a dynamic, more realistic setting, Fig.~\ref{fig:rolling_time_cdf} shows the rolling SHF–TTC CDFs as two VO‑controlled vehicles progressively close their separation distance.
The axis $\Delta x$ represents the relative distance between the vehicles. As shown in Fig.~\ref{fig:rolling_time_cdf}, the CDFs shift toward smaller SHF-TTC values, and the variance decreases as the relative distance decreases.

\subsection{Sensitivity analysis}
\label{sec:sensitivity}
To assess how the SHF-TTC responds to stochastic perturbations, each
noise coefficient was systematically scaled and the resulting CDFs
were recomputed.
\textbf{Ground vehicle.}  The positional and speed diffusions were swept
over
\(\sigma_{x},\sigma_{y},\sigma_{v}\in\{0.1,0.2,\ldots,0.6\}\), whereas the
heading term, an order of magnitude smaller, was varied as
\(\sigma_{\theta}\in\{0.01,0.02,\ldots,0.06\}\).
For clarity, every plot labels its horizontal axis simply
\(0.1\!-\!0.6\); the same tick marks implicitly apply to all four
coefficients.
\textbf{Flying vehicle.}  Here \(\sigma_{v}\) and
\(\sigma_{\gamma}\) are fixed at zero, whereas
\(\sigma_{x},\sigma_{y},\sigma_{z}\in\{0.1{:}0.1{:}0.6\}\) and the
smaller heading diffusion
\(\sigma_{\chi}\in\{0.01{:}0.01{:}0.06\}\) are swept.

\begin{figure}[!ht]
    \centering
    \begin{subfigure}[b]{0.43\textwidth}
        \centering
        \includegraphics[width=\linewidth]{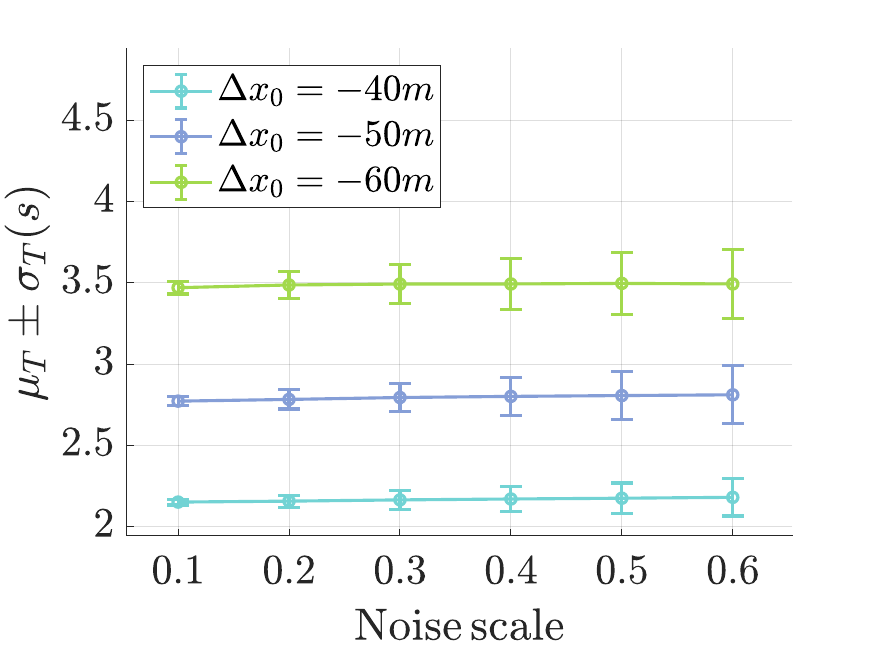}
        \caption{Ground vehicle}
        \label{fig:sensitivity_ground_2}
    \end{subfigure}%
    \hfill
    \begin{subfigure}[b]{0.43\textwidth}
        \centering
        \includegraphics[width=\linewidth]{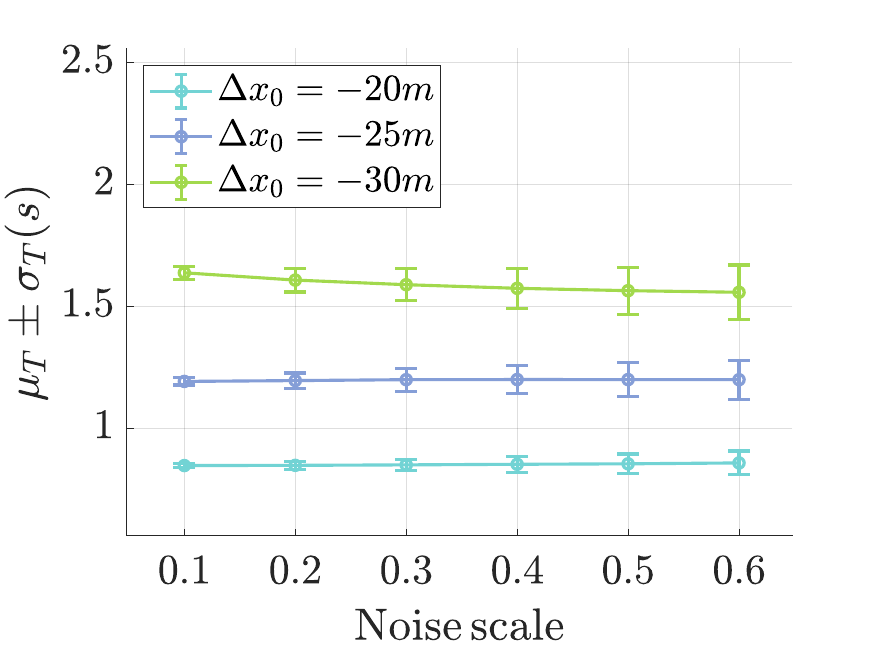}
        \caption{Flying vehicle}
        \label{fig:sensitivity_flying_2}
    \end{subfigure}%
    \caption{Mean and variance of SHF-TTC under varying noise scales.}
    \label{fig:sensitivity_mean_variance}
\end{figure}

\begin{figure}[!htbp]
    \centering

    \begin{subfigure}[b]{0.32\textwidth}
        \includegraphics[width=\textwidth]{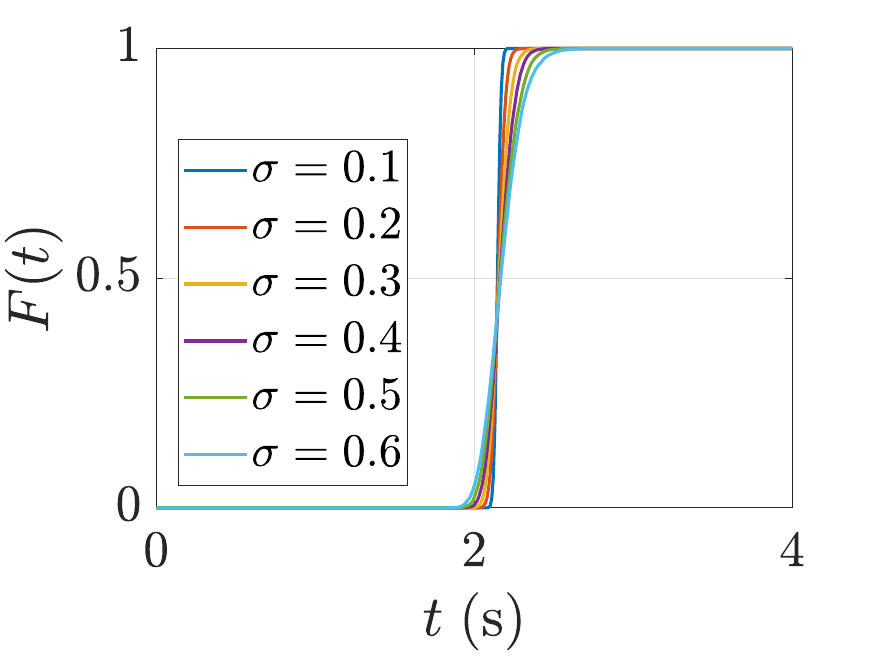}
        \caption{Ground-$\Delta x_0 = -40m$}
        \label{fig:sensitivity_sub1}
    \end{subfigure}
    \hfill
    \begin{subfigure}[b]{0.32\textwidth}
        \includegraphics[width=\textwidth]{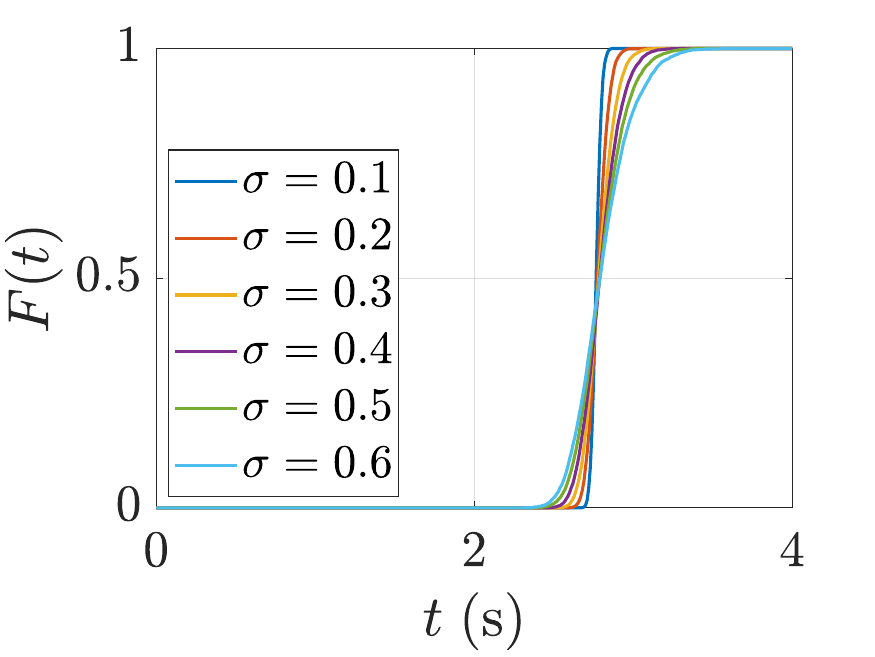}
        \caption{Ground-$\Delta x_0 = -50m$}
        \label{fig:sensitivity_sub2}
    \end{subfigure}
    \hfill
    \begin{subfigure}[b]{0.32\textwidth}
        \includegraphics[width=\textwidth]{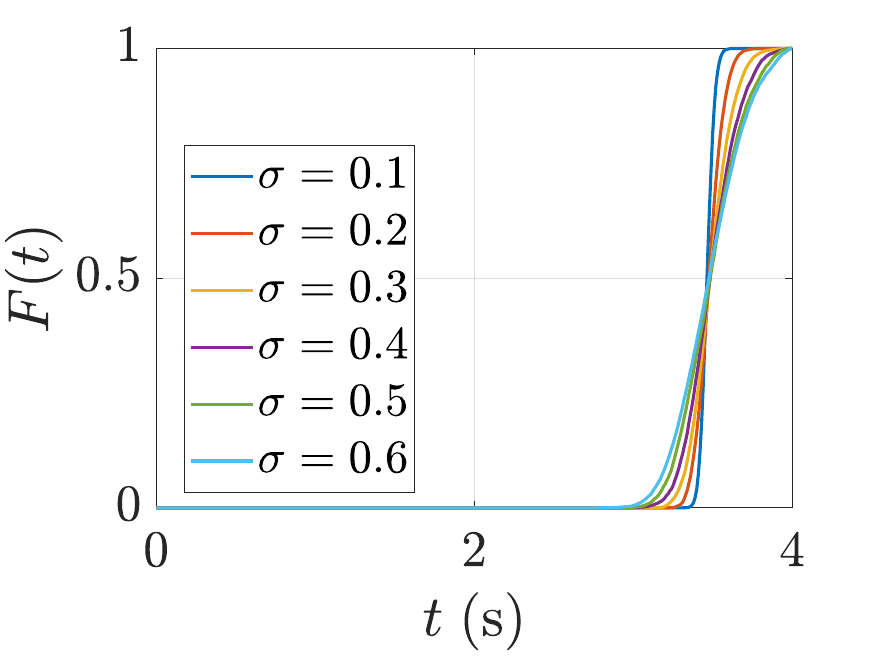}
        \caption{Ground-$\Delta x_0 = -60m$}
        \label{fig:sensitivity_sub3}
    \end{subfigure}

    \begin{subfigure}[b]{0.3\textwidth}
        \includegraphics[width=\textwidth]{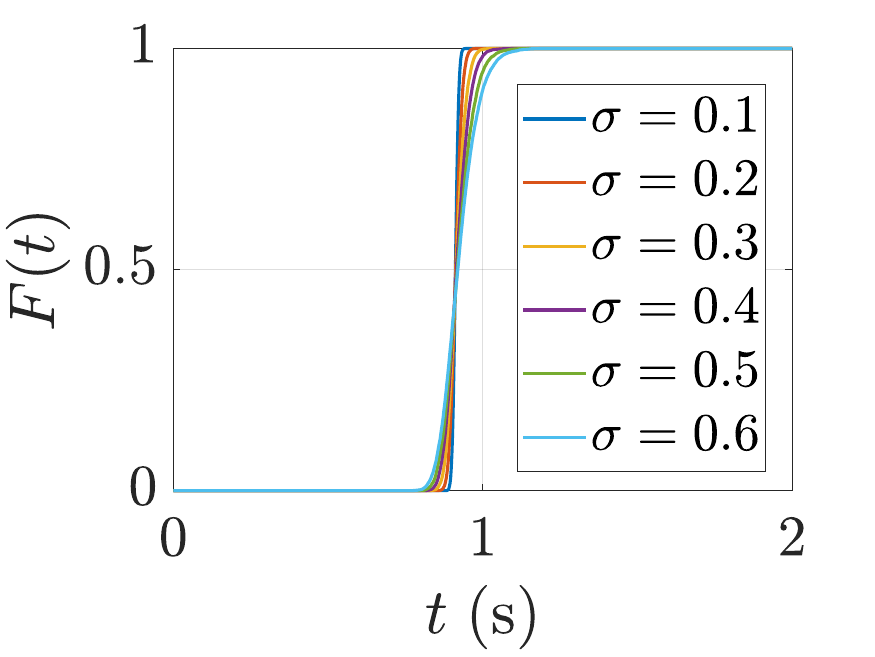}
        \caption{Flying-$\Delta x_0 = -20m$}
        \label{fig:sensitivity_sub4}
    \end{subfigure}
    \hfill
    \begin{subfigure}[b]{0.3\textwidth}
        \includegraphics[width=\textwidth]{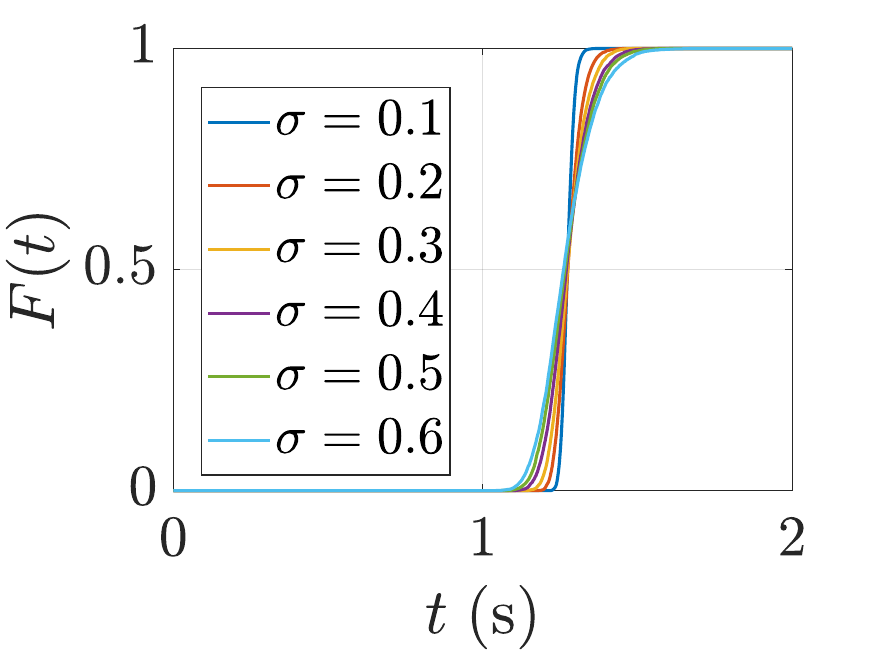}
        \caption{Flying-$\Delta x_0 = -25m$}
        \label{fig:sensitivity_sub5}
    \end{subfigure}
    \hfill
    \begin{subfigure}[b]{0.3\textwidth}
        \includegraphics[width=\textwidth]{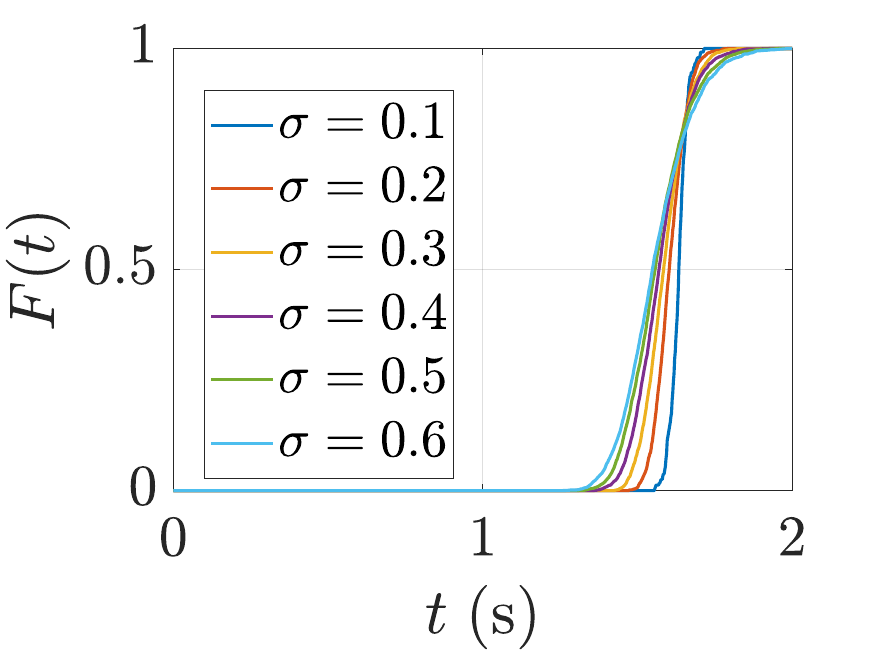}
        \caption{Flying-$\Delta x_0 = -30m$}
        \label{fig:sensitivity_sub6}
    \end{subfigure}

    \caption{SHF-TTC CDFs over various noise scales.}
    \label{fig:sensitivity_main}
\end{figure}

Fig.~\ref{fig:sensitivity_mean_variance} indicates that increasing the noise intensity barely alters the mean SHF-TTC, yet produces a strictly monotonic rise in its variance. This pattern suggests that the mean is largely governed by deterministic factors, namely the controller design and driver behavior, whereas stronger stochastic perturbations primarily manifest as a broader spread of outcomes. Fig.~\ref{fig:sensitivity_main} illustrates the evolution of the SHF-TTC CDFs across different initial conditions under varying noise scales.



\textbf{Amortised computational cost.}  Since the finite-difference
solver yields the entire collision-time field in a single run, its cost
can be amortised over all mesh points.  Retrieving the SHF--TTC
distribution for \emph{one hundred} initial states requires only
\(0.67\)~s in the ground-vehicle scenario and \(4.34\)~s in the
flying-vehicle scenario.  By contrast, re-simulating MC
trajectories for the same 100 starting points takes \(53.62\)~s and
\(193.54\)~s, respectively.  The KBE approach therefore reduces the
computational budget by approximately \(99\,\%\) (ground) and
\(98\,\%\) (flying) relative to the MC simulation, suggesting the usefulness of the developed theoretical framework.

\section{Conclusions}
\label{sec:conclusions}

This study introduces a unified analytical framework for estimating collision risk in stochastic traffic environments—covering both planar ground vehicles and three‑dimensional aerial platforms. Vehicle dynamics are described by SDEs, with exogenous uncertainties modeled as Wiener processes. Within this SDE formulation, collision time is cast as a first‑passage problem relative to a prescribed “safe” region, substantially extending prior deterministic, low‑fidelity safety‑margin computations.

Building on this formulation, we derive the full distribution of collision times by applying Itô’s lemma and the KBE. This derivation shows that the problem reduces to solving a parabolic partial differential equation, which can be handled efficiently by modern numerical schemes (for example, finite‑difference methods).

We validate the framework on both ground and aerial vehicles by comparing the SHF‑TTC distributions obtained from the KBE with Monte Carlo simulation results and observe excellent agreement in both cases. Sensitivity studies further demonstrate that larger noise scales produce greater dispersion in the SHF‑TTC distribution. Crucially, our KBE‑based approach delivers dramatic speedups—cutting computational time by about 99\% for ground‑vehicle scenarios and 98\% for aerial‑vehicle scenarios versus conventional Monte Carlo—underscoring its practical value.

While our SDE‑based framework captures stochasticity via Wiener processes, it assumes Gaussian disturbances and perfect knowledge of drift and diffusion parameters; real traffic noise may be non‑Gaussian or state‑dependent, and parameter uncertainty could degrade predictive accuracy \cite{zhang2025markov, jiang2024generic}. In future work, we will extend the approach to incorporate non‑Gaussian Lévy noise and online estimation of SDE parameters, and we plan to couple the KBE solver with multi‑agent dynamics to capture interactions among multiple vehicles. Further validation against large‑scale field data—particularly in dense urban and contested airspace environments—and integration with real‑time guidance or control strategies will be essential for transitioning this theory into operational collision‑warning systems.

\bibliographystyle{elsarticle-harv}



\bibliography{cas-refs}

\end{document}